\documentclass[letterpaper,twocolumn,10pt]{article}
\usepackage{usenix-2020-09}

\usepackage{xspace}
\usepackage{pifont}
\usepackage{booktabs}
\usepackage{array}
\newcolumntype{L}[1]{>{\raggedright\arraybackslash}p{#1}}
\usepackage{graphicx}
\usepackage{amsmath}
\usepackage{enumitem}
\usepackage{float}
\usepackage{tikz}

\newcommand{\sys}{Clearline\xspace}

\newcommand{\fld}[1]{\texttt{#1}}
\newcommand{\sysname}{\sys}

\makeatletter
\renewcommand\paragraph{\@startsection{paragraph}{4}{\z@}%
  {0.4ex \@plus 0.2ex \@minus 0.1ex}{-0.5em}{\normalfont\normalsize\bfseries}}
\makeatother

\graphicspath{{figures/}}

\makeatletter
\def\@maketitle{\newpage
 \vbox{
 \begin{center}%
  {\Large\bf \@title \par}%
  \vskip 0.15in minus 0.05in
  {\large\it
   \lineskip .5em
   \begin{tabular}[t]{c}\@author
   \end{tabular}\par}%
 \end{center}%
 \vskip 0.5em
 }
}
\makeatother

\setlist{listparindent=\parindent, parsep=0pt}

\begin{document}

\date{}
\title{Clearline: Multi-Host Dynamic Vector Search on Non-Coherent CXL Memory}

\author{
{\rm Qi Lin}\\
Arizona State University\\
{\small\tt qlin36@asu.edu}
\and
{\rm Zhenyu Zhang}\\
Arizona State University\\
{\small\tt zzhan641@asu.edu}
\and
{\rm Yong Chen}\\
Samsung\\
{\small\tt yongchen.1@samsung.com}
\and
{\rm Zhichao Cao}\\
Arizona State University\\
{\small\tt Zhichao.Cao@asu.edu}
}

\maketitle

\begin{abstract}

Graph-based approximate nearest neighbor search (ANNS) is widely used in recommendation systems and retrieval-augmented generation. CXL shared memory is a promising substrate for serving dynamic ANNS graph indexes across hosts. By enabling load/store access to a single graph copy, it avoids the storage and update costs of replication, as well as the cross-shard search overhead of sharding. However, shared CXL memory typically lacks cross-host cache coherence and atomics. On the update path, coordinating graph edits through software locks or synchronous messages incurs costly round trips. On the search path, explicit cache-line invalidations slow queries, while skipping them degrades recall.

Our key insight is that ANNS can tolerate temporary inconsistency in traversal state, requiring exact validation only on returned results and timely visibility rather than serialized edits. Therefore, we build Clearline, a dynamic ANNS system for non-coherent shared CXL memory. First, to avoid index-wide consistency, state separation isolates single-owner exact metadata and vectors from mutable neighbor hints on separate cache lines, validating only the final k results. Yet stale search state degrades recall, and synchronous repair stalls updates. Visibility coordination resolves both by refreshing modified lists strictly on access via local changed bits while decoupling fast local updates from background sweeping via substitute-neighbor forwarding. Finally, as host count grows, selective change processing curbs cross-host notification overhead by passing compact metadata over single-writer log rings and keeping route-preserving sweeps silent.

We evaluate Clearline on SIFT, DEEP, and SPACEV at 100M scale using a real CXL~2.0 memory device. At matched recall with eight emulated hosts sharing one index, Clearline achieves 8.6$\times$--18.6$\times$ higher update throughput and 4.1$\times$--8.0$\times$ higher search throughput than prior Vamana-based CXL ports and sharded baselines. It also retains 91\% of local DRAM search throughput, keeps P99 search latency within 1.14$\times$, and achieves sub-60\,ms P99 remote update visibility across all three datasets. These emulated-host device results and private-cache checks demonstrate that non-coherent shared CXL memory can support scalable concurrent graph search and updates without cross-host coherence or atomics.

\end{abstract}

\vspace{-10pt}
\section{Introduction}
\label{sec:intro}

Graph-based approximate nearest neighbor search (ANNS) powers recommendation systems and retrieval-augmented generation over hundreds of millions to billions of evolving vectors~\cite{rag,milvus}. Production services sustain high query throughput alongside continuous updates, with streaming 100M-scale recommendation indexes requiring up to 25K--30K updates/s~\cite{spfresh,helmsman}. At the same time, graph indexes such as Vamana~\cite{diskann} and HNSW~\cite{hnsw} incur large memory footprints that reach hundreds of gigabytes at scale~\cite{helmsman,flowann}. Although disk-based indexes such as DiskANN~\cite{diskann}, Starling~\cite{wang2024starling}, PipeANN~\cite{pipeann}, and OdinANN~\cite{odinann} offload indexes to SSDs to reduce memory cost~\cite{chen2021spann,spfresh}, latency-critical and high-throughput services still keep the full index in memory to avoid SSD I/O bottlenecks~\cite{helmsman,milvus}. 

To meet these throughput and memory capacity demands across multiple hosts, existing in-memory vector search systems typically rely on either replication or sharding. Replication-based deployments, such as read replicas in Milvus~\cite{milvus}, Manu~\cite{manu}, and Vearch~\cite{vearch}, maintain a full graph copy per host so queries run locally, but they multiply memory capacity and duplicate update work across hosts. Sharding-based systems, such as AnalyticDB-V~\cite{adbv}, Pyramid~\cite{pyramid}, and Harmony~\cite{harmony}, partition vectors into disjoint segments indexed across hosts~\cite{milvus,manu}, forcing queries to fan out across shards, perform redundant distance computations, and merge partial results.

Compute Express Link (CXL) shared memory, enabled by PCIe-attached devices~\cite{directcxl,pond}, offers a promising alternative by exposing a single graph copy to multiple hosts via ordinary load/store instructions. Sharing one copy avoids the storage and update amplification of replication, as well as the cross-shard search overhead of sharding. However, prior CXL-based vector search systems focus on static indexes~\cite{jang2023cxlanns}. Supporting concurrent multi-host updates on non-coherent shared CXL memory exposes a research gap, as the hardware shares memory without cross-host cache coherence or atomics~\cite{cxl-demystify,tigon}.

This lack of cross-host coherence and atomics directly collides with dynamic graph operations.
A search iteratively reads neighbor lists using local DRAM state, such as Product Quantization (PQ) codes~\cite{pq} and a node cache~\cite{diskann,pipeann}.
An insertion constructs the new node's neighbor list and appends back edges into nearby neighbors' lists~\cite{hnsw,freshdiskann,odinann}, while a deletion removes a vector and repairs incoming edges so queries do not stall on dead nodes~\cite{freshdiskann,odinann,greator,cleanann}.
On a shared CXL graph, updates thus mutate scattered neighbor lists that other hosts concurrently read or cache while leaving local DRAM state stale.
Existing dynamic graph indexes, such as hnswlib~\cite{hnswlib}, FreshDiskANN~\cite{freshdiskann}, and OdinANN~\cite{odinann}, assume coherent single-host memory or local SSDs where locks and coherent reads are inexpensive.
Porting them to non-coherent shared CXL memory, however, bottlenecks both the update and search paths due to costly cross-host synchronization and cache invalidations.

1) \textbf{Update path}, the absence of cross-host atomics turns every lock acquisition or synchronous coordination step into a cross-host round trip. On a real CXL 2.0 device, hnswlib's updates run 3.2$\times$ slower than on coherent memory, while OdinANN's inserts slow down by 1.8--2.1$\times$, with lock calls accounting for 55--75\% of added time (\S\ref{sec:motiv-prior}). Even without locks, update paths built for DRAM or SSDs spend substantial CPU time repairing neighbor lists during deletions, keeping update throughput far below streaming demands (\S\ref{sec:motiv-prior}).

2) \textbf{Search path}, the lack of cross-host cache coherence causes each host's cached graph lines and private state, such as PQ codes and node caches, to diverge from remote updates. Readers therefore face a sharp dilemma. Explicitly invalidating cached lines on every read degrades search throughput by 26\% in hnswlib and by up to 23$\times$ when scanning shared insert buffers as in FreshDiskANN (\S\ref{sec:motiv-prior}), whereas skipping invalidations leaves local state stale, causing substantial recall loss and risking deleted or half-written results. Consequently, directly adapting existing dynamic graph indexes to non-coherent shared CXL memory cannot sustain high search and update throughput while preserving recall and valid results, calling for a redesign built for non-coherent shared memory.

Our \textbf{key insight} is that \textit{ANNS can tolerate temporary inconsistency in search state. Only returned records require exact validation, while recall depends more on observing updates than on preserving every concurrent graph edit}. Translating this insight into a scalable index on non-coherent shared CXL memory raises three research challenges. \textbf{First}, exploiting relaxed consistency across non-coherent hosts poses the problem of how to isolate the minimal exact state for result validation while allowing the remaining search state to stay temporarily stale. \textbf{Second}, unbounded staleness in this search state degrades recall, raising the question of how to provide timely visibility of remote updates while sustaining high concurrent search and update throughput. \textbf{Third}, maintaining such visibility as more hosts share one index incurs overhead that grows with host count, leaving the challenge of how to keep this overhead from bottlenecking scale-out performance.

Therefore, we build Clearline, a dynamic graph-based ANNS system for non-coherent shared CXL memory that addresses these challenges through three mechanisms.

\paragraph{State separation (\S\ref{sec:state-separation}).}
Clearline separates each node into minimal exact state that governs answer validity (its metadata and raw vector) and mutable search hints that only guide traversal (its neighbor list and local DRAM state).
Each record's exact state resides on dedicated cache lines written solely by one owner host in a strict write-and-flush order, preventing cross-host overwrites without cross-host atomics, while neighbor lists sit on separate lines where concurrent edits can race harmlessly.
As a result, queries traverse cached hints without locks or per-hop invalidations and validate only the final $k$ candidates against their exact state to guarantee valid results.

\paragraph{Visibility coordination (\S\ref{sec:vis-coord}).}
Rather than locking concurrent graph edits, Clearline coordinates update visibility in software across both the search and update paths.
On the search path, asynchronous remote notifications set lightweight changed bits in each host's local DRAM so queries invalidate and refresh a neighbor list from CXL only when they actually visit a modified node.
On the update path, inserts proceed without locks and recycle deleted slots, while deletes leave live substitute neighbors inside the deleted slot so queries route past it immediately and a background sweeper cleans stale pointers lazily.

\begin{figure}[t]
\centering
\includegraphics[width=\columnwidth]{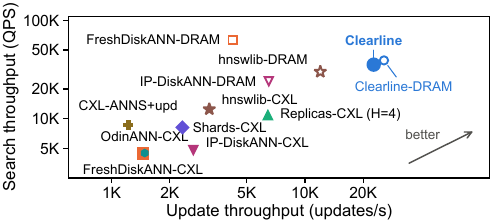}
\vspace{-18pt}
\caption{Update throughput against search throughput at recall 0.95, SIFT100M, eight hosts sharing one index (replicas at four). Filled: every prior index ported to the same CXL~2.0 device. Hollow: the same systems in local DRAM.}

\label{fig:f01}
\label{fig:teaser}
\end{figure}

\paragraph{Selective change processing (\S\ref{sec:selective}).}
Clearline curbs cross-host notification overhead at scale by reducing both what each notification carries and how often notifications are sent.
Each host announces changes through its own single-writer log ring in CXL carrying only compact metadata (without vector, PQ, or neighbor-list payloads), which peers drain asynchronously to mark local changed bits.
Moreover, background sweeps that replace a deleted entry with a neighbor already reachable through substitute forwarding stay silent without logging, cutting cross-host traffic while keeping traversal routes intact.

We implement Clearline in C++ and evaluate it on SIFT, DEEP, and SPACEV at 100M scale using a real CXL~2.0 memory device (\S\ref{sec:eval}). At matched recall with eight emulated hosts sharing one index, Clearline achieves 8.6$\times$--18.6$\times$ higher update throughput and 4.1$\times$--8.0$\times$ higher search throughput than prior Vamana-based CXL ports (FreshDiskANN, OdinANN, IP-DiskANN, and CXL-ANNS+upd) and Shards, while also outperforming CXL-ported hnswlib (Figure~\ref{fig:teaser}). At the same time, Clearline retains 88\% of the update and 91\% of the search throughput of the same engine in local DRAM, keeps P99 search latency within 1.14$\times$, and achieves sub-60\,ms P99 remote update visibility across all three datasets. Since our server sockets remain hardware-coherent, every timed device run explicitly executes the cache write-backs, fences, and invalidations needed across non-coherent hosts. We further verify Clearline under an adversarial private-cache model without coherence or atomics, passing every check with zero invalid results (\S\ref{sec:eval-fid}).

\section{Background}
\label{sec:bg}

\subsection{Graph-Based Dynamic ANNS}
\label{sec:bg-anns}

Graph-based ANNS indexes, such as Vamana~\cite{diskann} and HNSW~\cite{hnsw}, connect each vector to up to $R$ neighbors.
Queries run best-first beam search~\cite{diskann,pipeann} over a candidate pool of size $L$, iteratively expanding the closest unvisited node's adjacency list to return the top-$k$ vectors, evaluated by recall@$k$ (the fraction of true $k$ nearest neighbors returned).
To curb scattered random accesses, engines like DiskANN~\cite{diskann} keep compact product quantization (PQ) codes~\cite{pq} and a hot node cache in local DRAM, which in multi-host setups forms each host's per-host private state.

Dynamic graph indexes support continuous insertions and deletions alongside queries.
An insert finds nearby neighbors, prunes its list to at most $R$ entries, and appends back edges, while a delete removes a vector from results and clears incoming edges pointing to it.
Existing designs differ in when they repair incoming edges.
Patch-repair updates referring lists immediately by re-searching or substituting live neighbors~\cite{greator, ipdiskann}, merge-based systems like FreshDiskANN~\cite{freshdiskann} and OdinANN~\cite{odinann} amortize cleanup across periodic merges, and lazy deletion defers edge removal until rebuild while traversing deleted nodes~\cite{hnswlib}. Across these designs, insertions and deletions mutate scattered neighbor lists across the index, turning concurrent updates on a shared graph into cross-host modifications of lists that other hosts access or cache.

\vspace{-10pt}
\subsection{Non-Coherent Shared Memory}
\label{sec:bg-cxl}

Clearline targets non-coherent shared memory in which independent hosts concurrently map the same physical memory region (e.g., via Linux Device-DAX) and access it with ordinary loads and stores, without cross-host cache coherence or cross-host atomic operations.
While standard CXL~2.0 pooling assigns each Type-3 memory slice to one host at a time~\cite{pond}, concurrent multi-host sharing with software-managed coherence is supported by shared-memory CXL prototypes~\cite{directcxl,cxl-shm} and CXL~3.x shared memory (such as G-FAM~\cite{cxl3spec}).

Although each host stays coherent with the device, the shared region provides neither cross-host cache coherence nor cross-host atomics~\cite{cxl-demystify,tigon}.
Cached lines can thus grow stale across hosts, evictions write back entire 64\,B lines rather than individual modified bytes, and hardware instructions such as compare-and-swap cannot serve as cross-host locks.
Cross-host visibility therefore relies on software-managed coherence, where a writer flushes modified lines and issues a memory fence while a reader invalidates its cached copy before reloading~\cite{cxl-shm,tigon,megalon}.
While recent systems rely on small CXL~3.0 hardware-coherent regions~\cite{tigon,megalon}, early hardware offers limited coherent capacity for large vector indexes.
In this work, we assume no hardware-coherent region and use only ordinary loads, stores, cache-line write-backs, invalidations, and fences.

\section{Motivation}
\label{sec:motiv}

\vspace{-5pt}
\subsection{Single-Copy Static Search on CXL}
\label{sec:motiv-static}
\label{sec:motiv:share}
\label{sec:motiv:static}

One straightforward way to avoid cross-host coherence on a CXL 2.0 pool is to give each host its own private replica or shard, yet both options incur substantial overhead as host count grows. For example, a single SIFT100M graph index in our layout occupies 62.6~GB, and billion-scale graph indexes reach hundreds of gigabytes~\cite{helmsman,flowann}. Full replication multiplies both this memory footprint and every insert's neighbor search and pruning work by the number of hosts. Sharding avoids duplicated storage, yet hash-based sharding forces each query to probe all shards and merge partial results, incurring 1.21$\times$, 1.60$\times$, and 2.28$\times$ the distance computations of a single graph across two, four, and eight shards at recall@10 of 0.95 (\S\ref{sec:eval-prior}). Semantic partitioning can probe fewer shards, yet high-recall queries still span multiple shards while dynamic updates introduce partition skew and costly cross-shard rebalancing~\cite{quake,spfresh}. Sharing a single graph copy in CXL eliminates these memory, update, and cross-shard penalties.

In a static workload, multiple hosts can already share one graph over CXL 2.0 at near-DRAM speed. By keeping per-host private state (PQ codes and a node cache) in local DRAM and reading only the 64~B cache lines of expanded nodes from CXL, our static search engine runs within 3.5\% of the same engine in local DRAM on one host, and two hosts sharing the same CXL copy each retain 96\% of single-host search throughput (\S\ref{sec:eval-search}). Supporting concurrent updates across hosts, however, breaks this static picture, as writers modify shared neighbor lists without cross-host atomics while readers observe stale cached lines and private state.

\vspace{-10pt}
\subsection{Porting Dynamic Indexes to CXL 2.0 Fails}
\label{sec:motiv-prior}
\label{sec:motiv-porting}
\label{sec:motiv:prior}

\begin{figure}[t]
\centering
\includegraphics[width=\columnwidth]{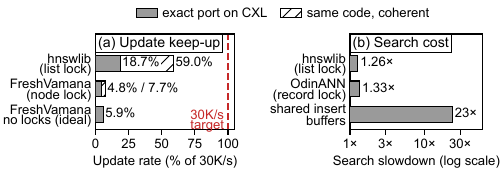}
\vspace{-10pt}
\caption{Prior update methods on one CXL~2.0 device (SIFT100M, two hosts, recall@10 $\approx$ 0.95). (a) Share of 30K/s target and (b) search slowdown vs.\ coherent/unshared runs.} %
\label{fig:f03}
\label{fig:motiv-ports}
\end{figure}

A natural first step toward supporting concurrent updates on a shared CXL graph is to adapt existing dynamic graph indexes. To cover the main design families, we port both lock-based indexes (hnswlib~\cite{hnswlib}, FreshVamana, and OdinANN~\cite{odinann}) and a merge-based index with shared insert buffers (FreshDiskANN~\cite{freshdiskann}) onto one CXL 2.0 device shared by two emulated hosts on SIFT100M (Figure~\ref{fig:motiv-ports}, setup in \S\ref{sec:eval-setup}). For these CXL adaptations, cross-host locks use a software lock service, and shared reads requiring freshness use explicit cache-line invalidations. To separate coordination overhead from algorithmic update cost and staleness, we also measure FreshVamana without locks and OdinANN without read invalidations.

\paragraph{Update path.}
Without cross-host atomics, every fine-grained lock acquisition becomes a cross-host round trip. On our CXL 2.0 device, hnswlib's updates run 3.2$\times$ slower than on coherent memory, with lock calls accounting for 86--94\% of update time, while OdinANN's inserts slow down by 1.8--2.1$\times$, with lock calls accounting for 55--75\% of the added time. Using a faster lock service would shorten queueing rather than eliminate cross-host round trips. FreshDiskANN avoids concurrent write locks by merging updates from a single writer, yet a full merge timed on one device slice sustains only about 510 updates/s. Removing locks alone does not solve update throughput either. Even on coherent memory, FreshVamana reaches only 7.7\% of the 30K updates/s target, and an idealized lock-free run of its update path on CXL 2.0 still completes only 5.9\% (Figure~\ref{fig:motiv-ports}a). This bottleneck stems from update algorithms built for local DRAM. Each insert reads about 16K device lines to compute exact neighbor distances (over 23$\times$ the 690 lines read per query). Likewise, each delete repairs roughly 72 incoming neighbor lists on average, consuming 379--501~$\mu$s of CPU time per delete.

\paragraph{Search path.}
Without cross-host cache coherence, a host's cached graph lines and local private state diverge from remote updates. Explicitly invalidating cached lines before every read preserves freshness yet severely degrades search throughput (Figure~\ref{fig:motiv-ports}b). hnswlib's exact port invalidates 18.7K lines per query and runs 26\% slower than on coherent memory, while OdinANN's locked record reads slow searches by 1.33$\times$. FreshDiskANN's searches, which scan every host's shared insert buffer, invalidate 50.8K lines per query and run 23$\times$ slower with eight writer hosts. Conversely, skipping invalidations leaves local state stale. Running OdinANN without cross-host invalidation drops recall@10 by 19.8--25.3 percentage points after 10\% index turnover and reduces retrieval of remote inserts by 65--92 percentage points. Moreover, reading uninvalidated lines exposes queries to deleted or partially written vectors, producing 400--921 invalid results per 1.9M queries when no result validation is applied (Figure~\ref{fig:motiv-tolerates}a).

\vspace{-5pt}
\subsection{What ANNS Tolerates on CXL}
\label{sec:motiv-tolerates}
\label{sec:motiv-tolerate}
\label{sec:motiv:findings}
\begin{figure}[t]
\centering
\includegraphics[width=\columnwidth]{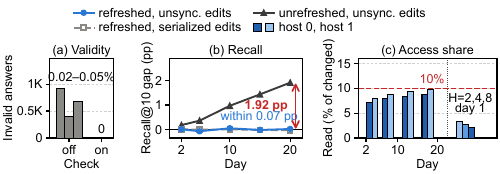}
\vspace{-10pt}
\caption{Consistency tolerance on CXL~2.0 (SIFT100M, two hosts, 20 days, 20\% turnover). (a) Invalid answers with final-$k$ check off/on (3 runs), (b) recall@10 gap to one host, and (c) share of changed lines read (plus $H=2,4,8$ on day~1).} %
\label{fig:f04}
\label{fig:motiv-tolerates}
\end{figure}

The ported systems fail on non-coherent CXL~2.0 as they rely on hardware coherence or fine-grained edit locking to keep shared state consistent. Unlike exact data structures, however, ANNS can tolerate temporary inconsistency in its search state. To quantify how far consistency can be relaxed without sacrificing validity, recall, or efficiency, we run a controlled characterization on SIFT100M across two emulated hosts sharing one CXL~2.0 device (Figure~\ref{fig:motiv-tolerates}). Following SPFresh~\cite{spfresh}, each simulated day replaces 1\% of the index (1\% inserts and 1\% deletes), and we track result validity, recall@10, and cache-line accesses over 20 simulated days (20\% total turnover, with full setup in \S\ref{sec:eval-setup}). This characterization yields three core findings supporting our central observation that ANNS tolerates temporary inconsistency in traversal state, requiring exact validation only on returned results and timely visibility rather than serialized edits.

\usetikzlibrary{arrows.meta,positioning,calc,decorations.pathreplacing,patterns,fit,backgrounds}
\definecolor{exactfill}{HTML}{FBE1D3}
\definecolor{exactedge}{HTML}{B5532A}
\definecolor{hintfill}{HTML}{DCE9F8}
\definecolor{hintedge}{HTML}{2A5F9E}
\definecolor{poolfill}{gray}{0.93}
\definecolor{failred}{HTML}{C62828}
\tikzset{
  dg/.style={line width=0.6pt, >={Stealth[length=4pt,width=3pt]}, font=\footnotesize},
  box/.style={draw, line width=0.6pt, rounded corners=1.5pt, fill=white, inner sep=2pt, align=center},
  exact/.style={box, fill=exactfill, draw=exactedge},
  hint/.style={box, fill=hintfill, draw=hintedge},
  data/.style={box, fill=black!6},
  ring/.style={box, pattern=north east lines, pattern color=black!25},
  private/.style={draw, dashed, line width=0.6pt, rounded corners=3pt},
  pool/.style={draw, line width=0.6pt, rounded corners=3pt, fill=poolfill},
  lbl/.style={font=\scriptsize, inner sep=1pt},
  stepl/.style={font=\small, inner sep=0.5pt, fill=white},
}

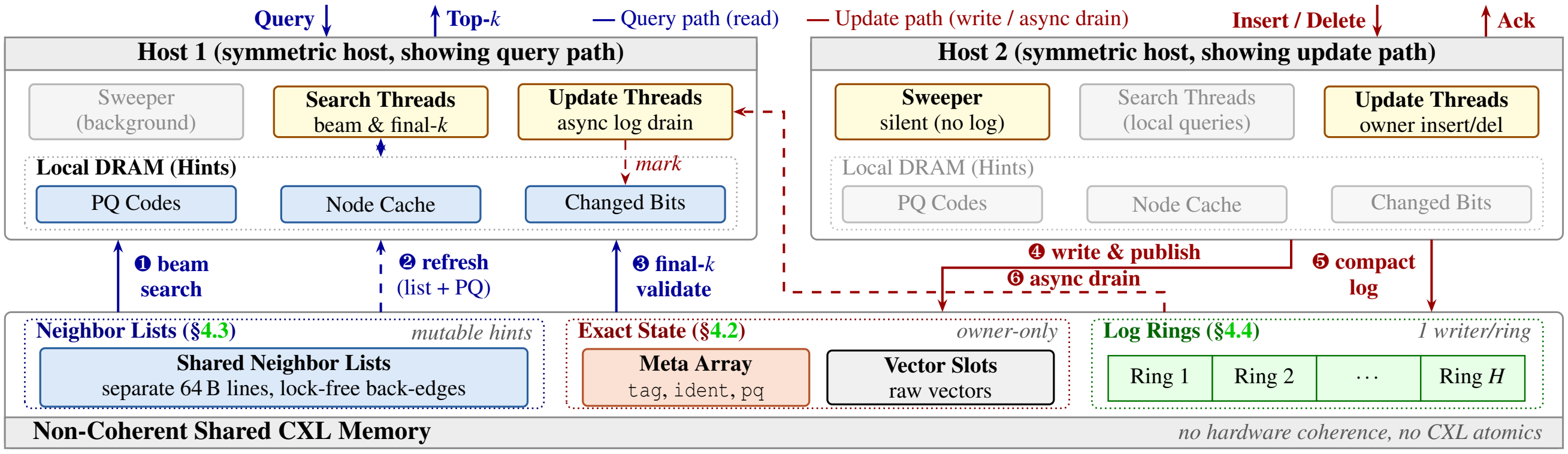
\begin{figure*}[t]
\centering
\begin{tikzpicture}[dg, x=1cm, y=1cm]
  \tikzset{
    panel/.style={draw=black!45, line width=0.55pt, rounded corners=2pt, fill=white},
    hdr/.style={draw=black!45, line width=0.55pt, fill=black!7, font=\footnotesize\bfseries},
    grp/.style={draw=black!35, line width=0.5pt, densely dotted, rounded corners=2pt},
    th/.style={box, fill=yellow!16, draw=orange!60!black, minimum height=0.54cm, inner sep=1.5pt, font=\scriptsize\bfseries, align=center},
    thoff/.style={box, fill=black!4, draw=black!28, text=black!45, minimum height=0.54cm, inner sep=1.5pt, font=\scriptsize, align=center},
    pill/.style={box, minimum height=0.40cm, inner sep=1.5pt, font=\scriptsize, align=center},
    pilloff/.style={box, fill=black!3, draw=black!25, text=black!45, minimum height=0.40cm, inner sep=1.5pt, font=\scriptsize, align=center},
    slbl/.style={lbl, font=\scriptsize\bfseries, inner sep=1pt, align=center},
    note/.style={lbl, font=\scriptsize\itshape, text=black!65, inner sep=1pt, align=center}
  }

  \begin{scope}[yshift=-0.45cm]
  \draw[->, line width=0.75pt, blue!60!black] (3.55,5.34) -- (3.55,4.98);
  \node[slbl, text=blue!60!black, anchor=east] at (3.47,5.17) {Query};
  \draw[->, line width=0.75pt, blue!60!black] (4.75,4.98) -- (4.75,5.34);
  \node[slbl, text=blue!60!black, anchor=west] at (4.83,5.17) {Top-$k$};

  \draw[->, line width=0.75pt, red!60!black] (15.15,5.34) -- (15.15,4.98);
  \node[slbl, text=red!60!black, anchor=east] at (15.07,5.17) {Insert / Delete};
  \draw[->, line width=0.75pt, red!60!black] (16.35,4.98) -- (16.35,5.34);
  \node[slbl, text=red!60!black, anchor=west] at (16.43,5.17) {Ack};

  \node[lbl, font=\scriptsize] at (9.45,5.17)
    {\textcolor{blue!60!black}{\textbf{---} Query path (read)} \quad \textcolor{red!60!black}{\textbf{---} Update path (write / async drain)}};

  \draw[panel] (0.00,2.75) rectangle (8.30,4.98);
  \draw[hdr]   (0.00,4.62) rectangle (8.30,4.98) node[midway] {Host 1 (symmetric host, showing query path)};

  \node[thoff, minimum width=2.36cm] (h1swp) at (1.45,4.16) {Sweeper\\{\scriptsize (background)}};
  \node[th,    minimum width=2.36cm] (h1src) at (4.15,4.16) {Search Threads\\{\normalfont\scriptsize beam \& final-$k$}};
  \node[th,    minimum width=2.36cm] (h1upd) at (6.85,4.16) {Update Threads\\{\normalfont\scriptsize async log drain}};

  \draw[grp] (0.22,2.86) rectangle (8.08,3.66);
  \node[lbl, font=\scriptsize\bfseries, anchor=west] at (0.30,3.53) {Local DRAM (Hints)};
  \node[pill, hint, minimum width=2.20cm] (h1pq) at (1.45,3.14) {PQ Codes};
  \node[pill, hint, minimum width=2.20cm] (h1nc) at (4.15,3.14) {Node Cache};
  \node[pill, hint, minimum width=2.20cm] (h1cb) at (6.85,3.14) {Changed Bits};

  \draw[<->, line width=0.5pt, blue!60!black] (h1src.south) -- (4.15,3.66);
  \draw[->, dashed, line width=0.55pt, red!60!black] (h1upd.south) -- (h1cb.north)
    node[midway, right=2pt, note, text=red!60!black] {mark};

  \draw[panel] (8.90,2.75) rectangle (17.20,4.98);
  \draw[hdr]   (8.90,4.62) rectangle (17.20,4.98) node[midway] {Host 2 (symmetric host, showing update path)};

  \node[th,    minimum width=2.36cm] (h2swp) at (10.35,4.16) {Sweeper\\{\normalfont\scriptsize silent (no log)}};
  \node[thoff, minimum width=2.36cm] (h2src) at (13.05,4.16) {Search Threads\\{\scriptsize (local queries)}};
  \node[th,    minimum width=2.36cm] (h2upd) at (15.75,4.16) {Update Threads\\{\normalfont\scriptsize owner insert/del}};

  \draw[grp, draw=black!25] (9.12,2.86) rectangle (16.98,3.66);
  \node[lbl, font=\scriptsize, text=black!45, anchor=west] at (9.20,3.53) {Local DRAM (Hints)};
  \node[pilloff, minimum width=2.20cm] (h2pq) at (10.35,3.14) {PQ Codes};
  \node[pilloff, minimum width=2.20cm] (h2nc) at (13.05,3.14) {Node Cache};
  \node[pilloff, minimum width=2.20cm] (h2cb) at (15.75,3.14) {Changed Bits};

  \end{scope}

  \draw[panel] (0.00,0.00) rectangle (17.20,1.50);
  \draw[hdr]   (0.00,0.00) rectangle (17.20,0.34);
  \node[font=\footnotesize\bfseries, anchor=west] at (0.18,0.17) {Non-Coherent Shared CXL Memory};
  \node[note, anchor=east]                        at (17.02,0.17) {no hardware coherence, no CXL atomics};

  \draw[grp, draw=blue!45!black] (0.22,0.44) rectangle (5.95,1.42);
  \node[lbl, font=\scriptsize\bfseries, text=blue!50!black, anchor=west] at (0.30,1.28) {Neighbor Lists (\S\ref{sec:vis-coord})};
  \node[note, anchor=east]                                               at (5.87,1.28) {mutable hints};
  \node[pill, hint, minimum width=5.38cm, minimum height=0.52cm] (cxlList) at (3.08,0.78)
    {\textbf{Shared Neighbor Lists}\\{\scriptsize separate 64\,B lines, lock-free back-edges}};

  \draw[grp, draw=red!50!black] (6.20,0.44) rectangle (11.75,1.42);
  \node[lbl, font=\scriptsize\bfseries, text=red!50!black, anchor=west] at (6.28,1.28) {Exact State (\S\ref{sec:state-separation})};
  \node[note, anchor=east]                                              at (11.67,1.28) {owner-only};
  \node[pill, exact, minimum width=2.50cm, minimum height=0.52cm] (cxlMeta) at (7.63,0.78)
    {\textbf{Meta Array}\\{\scriptsize \fld{tag}, \fld{ident}, \fld{pq}}};
  \node[pill, data,  minimum width=2.50cm, minimum height=0.52cm] (cxlVec)  at (10.33,0.78)
    {\textbf{Vector Slots}\\{\scriptsize raw vectors}};

  \draw[grp, draw=green!45!black] (12.00,0.44) rectangle (16.98,1.42);
  \node[lbl, font=\scriptsize\bfseries, text=green!40!black, anchor=west] at (12.08,1.28) {Log Rings (\S\ref{sec:selective})};
  \node[note, anchor=east]                                                at (16.90,1.28) {1 writer/ring};
  \def\rx{12.18}
  \foreach \i/\t in {0/Ring 1, 1/Ring 2, 2/$\cdots$, 3/Ring $H$} {
    \draw[fill=green!10, draw=green!45!black, line width=0.45pt] (\rx+\i*1.15,0.52) rectangle ++(1.15,0.50)
      node[midway, font=\scriptsize] {\t};
  }

  \draw[->, line width=0.75pt, blue!60!black] (1.25,1.50) -- (1.25,2.30);
  \node[slbl, text=blue!60!black, anchor=west] at (1.38,1.90) {\ding{182}\ beam\\search};

  \draw[->, dashed, line width=0.75pt, blue!60!black] (4.15,1.50) -- (4.15,2.30);
  \node[slbl, text=blue!60!black, anchor=west] at (4.28,1.90) {\ding{183}\ refresh\\{\normalfont\scriptsize (list + PQ)}};

  \draw[->, line width=0.75pt, blue!60!black] (6.75,1.50) -- (6.75,2.30);
  \node[slbl, text=blue!60!black, anchor=west] at (6.88,1.90) {\ding{184}\ final-$k$\\validate};

  \draw[->, line width=0.75pt, red!60!black] (14.20,2.30) -- (14.20,1.99) -- (10.35,1.99) -- (10.35,1.50);
  \node[slbl, text=red!60!black] at (12.25,2.15) {\ding{185}\ write \& publish};

  \draw[->, line width=0.75pt, red!60!black] (15.75,2.30) -- (15.75,1.50);
  \node[slbl, text=red!60!black, anchor=east] at (15.62,1.90) {\ding{186}\ compact\\log};

  \draw[->, dashed, line width=0.75pt, red!60!black]
    (12.80,1.50) -- (12.80,1.72) -- (8.60,1.72) -- (8.60,3.71) -- (h1upd.east);
  \node[slbl, text=red!60!black] at (11.80,1.855) {\ding{187}\ async drain};
\end{tikzpicture}
\vspace{-6pt} %
\caption{System overview. All hosts are symmetric and share one dynamic graph index on non-coherent shared CXL memory. Host~1 illustrates the query path (\ding{182}--\ding{184}, blue), and Host~2 illustrates an owner update (\ding{185}--\ding{187}, red).}
\label{fig:overview}
\end{figure*}
\paragraph{Finding 1. Only returned results require exact state (Figure~\ref{fig:motiv-tolerates}a).}
We first examine what minimal state requires exactness to prevent invalid answers. A returned result is invalid only if its record was deleted, its slot was reused, or its vector was read half-written. Traversal state, including neighbor lists, PQ codes, and node caches, only guides candidate exploration, so temporary staleness or torn reads there affect search quality rather than result validity as long as the final $k$ candidates are validated against exact liveness and identity metadata. Even when local state is never refreshed and neighbor-list edits race concurrently, validating only the final $k$ results eliminates all invalid answers, reducing invalid results from 400--921 per 1.9M queries to zero.

\paragraph{Finding 2. Recall loss comes from outdated local state, not unsynchronized graph edits (Figure~\ref{fig:motiv-tolerates}b).}
Validating the final $k$ results guarantees result validity, yet it does not protect search quality, raising the question of what actually degrades recall under concurrent multi-host updates. To separate the effect of unsynchronized edits from that of outdated local state, we compare three configurations over 20 simulated days, namely refreshed local state with unsynchronized neighbor-list edits, refreshed local state with serialized edits, and unrefreshed local state with unsynchronized edits. Throughout the 20-day run, unsynchronized edits with refreshed local state track serialized edits within 0.07 percentage points, showing that concurrent list edits without synchronization have negligible impact on recall. In contrast, unrefreshed local state loses 1.92 percentage points after 20\% turnover (over 27$\times$ the gap from unsynchronized edits), consistent with the 19.8--25.3\,pp drop seen when running OdinANN without invalidation (\S\ref{sec:motiv-prior}). A shared dynamic graph can therefore avoid edit locks as long as remote updates become visible in time.

\paragraph{Finding 3. Search accesses are concentrated while updates are spread (Figure~\ref{fig:motiv-tolerates}c).}
Making remote updates visible in time preserves recall, yet eagerly refreshing every remote change would reintroduce heavy overhead, raising the question of how many remote modifications a host's queries actually read. We observe that queries repeatedly visit a small hot set of nodes while concurrent updates modify cache lines scattered across the entire index. Over the 20-day SIFT100M run, a host's queries read under 10\% (7.1--9.8\%) of the cache lines modified by the other host. Maintaining visibility therefore does not require invalidating every remote modification eagerly, as lazy on-access invalidation and refresh suffice.

\vspace{-10pt}
\section{Design}
\label{sec:design}

\vspace{-5pt}
\subsection{System Overview}
\label{sec:overview}

Clearline serves one dynamic graph index in non-coherent shared CXL memory accessed by $H$ hosts (Figure~\ref{fig:overview}).
Clients send queries to any host, while each insert or delete routes to an owner host by hashing the vector's tag modulo $H$, avoiding request forwarding.
Each host runs search threads, update threads that apply owned updates and asynchronously drain peer log rings, and one background sweeper cleaning stale entries in owned lists, keeping remote updates visible within a configurable freshness target (1\,s by default).

\paragraph{Memory and state layout.}
Through state separation (\S\ref{sec:state-sep}), non-coherent shared CXL memory holds three structures, namely a fixed-size slot array (vector and neighbor list per slot), a metadata array with one owner-written entry per slot (tag, liveness, identity, PQ code), and one single-writer circular log ring per host.
In local DRAM, each host keeps lightweight private state consisting of PQ codes, a node cache, and per-slot changed bits flagging remotely modified lists.
Both CXL neighbor lists and local DRAM state act as mutable search hints traversed without locks or coherence.

\paragraph{Query execution.}
A search thread traverses hints via lock-free beam search (\ding{182}).
When visiting a slot with its changed bit set, it invalidates and reloads that slot's CXL neighbor list and copies any missing or stale PQ code from its meta entry (\ding{183}).
After traversal, it validates candidates against meta entries, dropping deleted or overwritten records and advancing through the pool until collecting $k$ valid results (\ding{184}).

\paragraph{Update execution.}
For an insert, the owner finds neighbors using local PQ codes, writes the vector and neighbor list into an unused owned slot, publishes it with one meta write, and appends lock-free back edges (\ding{185}).
For a delete, it marks the meta entry deleted and writes live substitute neighbors into the slot so queries route past it without immediate incoming-edge repair.
Through visibility coordination (\S\ref{sec:vis-coord}), stale references are cleaned up asynchronously without locks, either when a later nearby insert reuses the deleted slot or when the owner's sweeper replaces dead entries with their live substitutes. 
Rather than sending payloads, selective change processing (\S\ref{sec:sel-proc}) logs only compact change metadata (type and modified list IDs) to the owner's ring (\ding{186}) and keeps route-preserving sweeps silent, while peers drain rings asynchronously to set local changed bits (\ding{187}).

\vspace{-10pt}
\subsection{State Separation}
\label{sec:state-separation}
\label{sec:state-sep}\label{sec:design1}\label{sec:design1:cost} %

Sharing one dynamic graph index on non-coherent shared CXL memory exposes two correctness hazards. Concurrent writes from different hosts can silently overwrite each other in CXL memory, and concurrent searches can return deleted or partially overwritten vectors. State separation eliminates both hazards while letting graph traversal run without locks or per-hop cache-line invalidations.

\paragraph{Why naive layouts and per-hop checks fail.}
Without cross-host coherence, each host caches 64\,B lines privately, so when two hosts modify different bytes in the same line, the later eviction writes back the entire line and overwrites the earlier update.
In a two-host private-cache simulation where each host performs 4,000 increments on its own 8\,B counter, sharing one 64\,B line loses 433 increments, whereas separate lines lose zero.
Meanwhile, reading uninvalidated vectors leaks 400 to 921 invalid results per 1.9M queries (\S\ref{sec:motiv-tolerate}), yet locking or invalidating every visited node slows search by 26\% to 23$\times$ (\S\ref{sec:motiv-porting}).
Both hazards stem from keeping all fields of a graph node under one uniform layout and synchronization policy, motivating a separation between data that governs answer validity and data that only guides traversal.

\usetikzlibrary{arrows.meta,positioning,calc,decorations.pathreplacing,patterns,fit,backgrounds}
\definecolor{exactfill}{HTML}{FBE1D3}
\definecolor{exactedge}{HTML}{B5532A}
\definecolor{hintfill}{HTML}{DCE9F8}
\definecolor{hintedge}{HTML}{2A5F9E}
\definecolor{poolfill}{gray}{0.93}
\definecolor{failred}{HTML}{C62828}
\tikzset{
  dg/.style={line width=0.6pt, >={Stealth[length=4pt,width=3pt]}, font=\footnotesize},
  box/.style={draw, line width=0.6pt, rounded corners=1.5pt, fill=white, inner sep=2pt, align=center},
  exact/.style={box, fill=exactfill, draw=exactedge},
  hint/.style={box, fill=hintfill, draw=hintedge},
  data/.style={box, fill=black!6},
  ring/.style={box, pattern=north east lines, pattern color=black!25},
  private/.style={draw, dashed, line width=0.6pt, rounded corners=3pt},
  pool/.style={draw, line width=0.6pt, rounded corners=3pt, fill=poolfill},
  lbl/.style={font=\scriptsize, inner sep=1pt},
  stepl/.style={font=\small, inner sep=0.5pt, fill=white},
}

\begin{figure}[t]
\centering
\begin{tikzpicture}[dg, x=1cm, y=1cm]
  \tikzset{ev/.style={box, minimum height=0.42cm, inner sep=2pt, font=\scriptsize},
           ttl/.style={font=\scriptsize\bfseries, inner sep=1pt}}
  \def\w{0.9}
  \node[lbl, anchor=south west] at (0,0.41) {\textbf{(a)} slot $s$ in CXL (64\,B-aligned, 9 lines for SIFT)};
  \draw[data, rounded corners=0pt] (0,0) rectangle (2*\w,0.38);
  \draw[hint, rounded corners=0pt] (2*\w,0) rectangle (9*\w,0.38);
  \foreach \i in {1,3,4,5,6,7,8} {\draw[line width=0.3pt] (\i*\w,0) -- ++(0,0.07) (\i*\w,0.38) -- ++(0,-0.07);}
  \draw[line width=0.6pt] (2*\w,0) -- (2*\w,0.38);
  \node[lbl] at (\w,0.19) {vector};
  \node[lbl] at (5.5*\w,0.19) {neighbor list, 7 lines: count + up to $R{=}96$ IDs (lock-free hint)};
  \draw[decorate, decoration={brace, mirror, amplitude=3pt}] (0.02,-0.04) -- (2*\w-0.02,-0.04)
     node[pos=0, below=3pt, anchor=north west, xshift=-2pt, lbl, align=left]
     {2 lines: owner only, rewritten only while deleted\\line 2: sub-neighbors when $\text{del}{=}1$ (\S\ref{sec:vis-coord})};
  \def\b{0.126}
  \begin{scope}[yshift=-1.62cm]
    \foreach \e/\nm in {0/s, 32/s'} {
      \draw[exact, rounded corners=0pt] (\e*\b,0) rectangle ++(8*\b,0.38);
      \draw[exact, rounded corners=0pt] (\e*\b+8*\b,0) rectangle ++(4*\b,0.38);
      \draw[exact, rounded corners=0pt] (\e*\b+12*\b,0) rectangle ++(20*\b,0.38);
      \node[lbl] at (\e*\b+4*\b,0.19) {\fld{ident}};
      \node[lbl, inner sep=0pt] at (\e*\b+10*\b,0.19) {\fld{tag}};
      \node[lbl] at (\e*\b+22*\b,0.19) {\fld{pq}};
    }
    \draw[line width=1.1pt] (32*\b,-0.02) -- (32*\b,0.40);
    \draw[decorate, decoration={brace, amplitude=3pt}] (0.02,0.42) -- (32*\b-0.02,0.42)
       node[midway, above=2pt, lbl] {slot $s$: 8 + 4 + 20\,B}; %
    \draw[decorate, decoration={brace, amplitude=3pt}] (32*\b+0.02,0.42) -- (64*\b-0.02,0.42)
       node[midway, above=2pt, lbl] {slot $s'$, same owner};
    \draw[decorate, decoration={brace, mirror, amplitude=3pt}] (0.02,-0.04) -- (64*\b-0.02,-0.04)
       node[midway, below=2pt, lbl] {one 64\,B \fld{meta} line (same owner, disjoint ranges), \fld{ident}\,$=$\,(deleted bit, publish ID)};
  \end{scope}

  \begin{scope}[yshift=-2.78cm]
    \node[lbl, anchor=south west] at (0,0.34) {\textbf{(b)} publication order};
    \node[ev, exact, minimum width=1.05cm, align=center] (b1) at (2.22,0) {Live\\$(0,p)$};
    \node[ev, data,  minimum width=1.05cm, align=center] (b2) at (4.92,0) {Deleted\\$(1,p)$};
    \node[ev, exact, minimum width=1.05cm, align=center] (b3) at (7.57,0) {Reused\\$(0,p{+}1)$};
    \draw[->, line width=0.5pt] (0.05,0) -- (b1.west)
      node[midway, above=1.5pt, lbl, font=\tiny] {\textbf{insert}}
      node[midway, below=1.5pt, lbl, font=\tiny] {vec $\to$ meta};
    \draw[->, line width=0.5pt] (b1.east) -- (b2.west)
      node[midway, above=1.5pt, lbl, font=\tiny] {\textbf{delete}}
      node[midway, below=1.5pt, lbl, font=\tiny] {meta $\to$ sub-nbrs};
    \draw[->, line width=0.5pt] (b2.east) -- (b3.west)
      node[midway, above=1.5pt, lbl, font=\tiny] {\textbf{reuse}}
      node[midway, below=1.5pt, lbl, font=\tiny] {vec $\to$ meta};
  \end{scope}

  \begin{scope}[yshift=-3.76cm]
    \node[lbl, anchor=south west] at (0,0.30) {\textbf{(c)} final-$k$ validation (3 fenced rounds)};
    \node[ev, exact, minimum width=1.45cm] (r1) at (0.78,0) {R1: meta};
    \node[ev, data,  minimum width=1.45cm] (r2) at (3.00,0) {R2: vector};
    \node[ev, exact, minimum width=1.45cm] (r3) at (5.22,0) {R3: meta};
    \node[lbl, anchor=west] (ok) at (6.72,0) {\ding{51}\ keep};
    \node[lbl, anchor=west, text=failred] (no) at (6.72,-0.52) {\ding{55}\ drop \& refill};
    \draw[->, line width=0.5pt] (r1.east) -- (r2.west)
      node[midway, above=1pt, lbl, font=\tiny] {live};
    \draw[->, line width=0.5pt] (r2.east) -- (r3.west);
    \draw[->, line width=0.5pt] (r3.east) -- (ok.west)
      node[midway, above=1pt, lbl, font=\tiny] {match};
    \draw[->, line width=0.45pt, failred] (r1.south) |- (no.west);
    \draw[line width=0.45pt, failred] (r3.south) -- (5.22,-0.52);
    \node[lbl, font=\tiny, text=failred, anchor=west] at (0.84,-0.36) {$\text{del}_1{=}1$};
    \node[lbl, font=\tiny, text=failred, anchor=west] at (5.28,-0.36) {mismatch};
  \end{scope}
\end{tikzpicture}
\caption{State separation. (a) SIFT slot and \texttt{meta} cache-line layout (single-owner exact state in rose), (b) flush-ordered publication for $\texttt{ident}=(\text{del},\text{pub})$, and (c) three-round fenced final-$k$ validation (40 lines for $k=10$).} %
\label{fig:state-sep}
\label{fig:f06}
\label{fig:f07}
\end{figure}
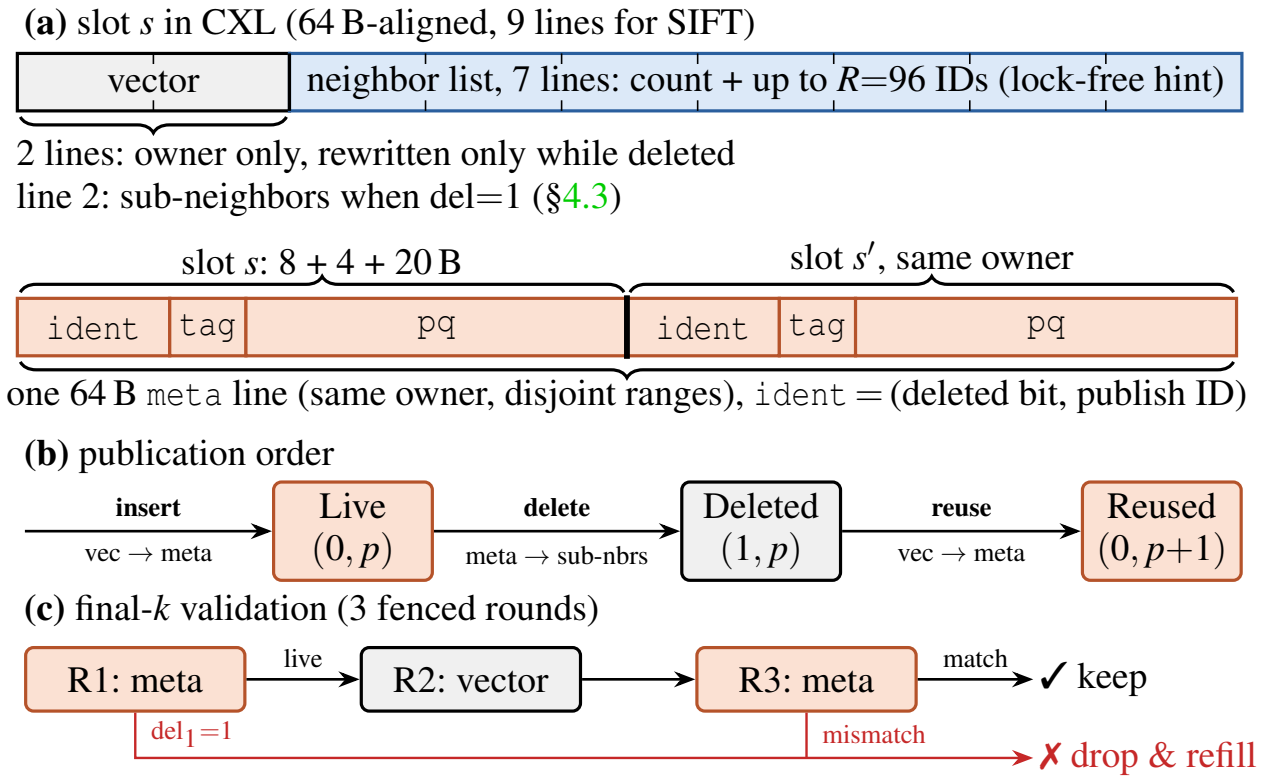

\paragraph{Cache-line-isolated state layout.}
Following this split, \sysname{} partitions each node's CXL state into single-owner exact state and multi-writer routing hints on separate 64\,B cache lines (Figure~\ref{fig:state-sep}a). Exact metadata resides in a dedicated \texttt{meta} array, where each 32\,B entry (for 20\,B PQ, larger on DEEP) packs an 8\,B \texttt{ident} field (deleted bit plus monotonic publish ID), a 4\,B tag, and a 20\,B PQ code. At 100M vectors, this \texttt{meta} array occupies 3.2\,GB. Each host allocates slots from its own disjoint range, ensuring that the two 32\,B entries sharing a 64\,B cache line always belong to the same owner host. Vectors and neighbor lists reside in a separate 64\,B-aligned slot array. 

For SIFT, each slot places its 128\,B raw vector across two owner-only cache lines, repurposing the second line while the slot is deleted to store substitute neighbor IDs that help searches route past the deleted slot. The slot's neighbor list occupies seven separate cache lines (448\,B), holding a neighbor count and up to $R=96$ neighbor slot IDs that any host can update without locks. Isolating single-owner exact state onto dedicated 64\,B lines eliminates cross-host write-back clobbering on tags, identities, PQ codes, and vectors. Since neighbor lists are purely advisory hints, concurrent back-edge races or stale reads affect only traversal paths, not validity.

\paragraph{Publication ordering.}
Cache-line isolation prevents cross-host clobbering, yet independent hosts still require a strict store, flush, and invalidation order so remote readers never pair a live identity with unwritten or overwritten bytes.
Denote a slot's 8\,B naturally aligned \texttt{ident} field as $(\text{del}, \text{pub})$, where $\text{del}$ is the deleted bit and $\text{pub}$ is its monotonic publish ID (Figure~\ref{fig:state-sep}b).
Every state transition commits through a single 8\,B aligned store to \texttt{ident} rather than a 32\,B atomic write.
To insert a vector into an unused slot at publish ID $p$, the owner writes the vector coordinates, initial neighbor list, \texttt{tag}, and PQ code, then flushes those lines to CXL memory (\texttt{clwb} and \texttt{sfence}).
Only after that fence completes does the owner publish $\texttt{ident} = (0, p)$ with a single 8\,B aligned store and flush \texttt{meta} (\texttt{clwb} and \texttt{sfence}).
Any remote reader that invalidates and fences before loading \texttt{ident} is therefore guaranteed that the matching \texttt{tag}, PQ code, and vector bytes already reside in CXL memory.
The owner then appends lock-free back-edges into its neighbors' hint lines.

To delete a live slot at $(0, p)$, the owner first flips \texttt{ident} to $(1, p)$ with a single 8\,B store and flushes \texttt{meta} so readers immediately treat the slot as deleted, then writes and flushes substitute neighbor IDs into the slot's second vector line.
When reusing that deleted slot, the owner keeps \texttt{ident} at $(1, p)$ while writing and flushing the new vector, neighbor list, \texttt{tag}, and PQ code to CXL memory, then publishes $\texttt{ident} = (0, p+1)$ with a single 8\,B aligned store and flushes \texttt{meta}.
Any concurrent reader starting with $(0, p)$ thus observes either $(1, p)$ or $(0, p+1)$ if the slot is deleted or reused.

\paragraph{Final-$k$ validation and cost.}
State separation lets beam search traverse cached neighbor lists without locks or per-hop invalidations, running exactness checks only after traversal finishes. At the end of each query, the search thread validates candidates in batches of up to $k$ in beam order across three fenced rounds over CXL memory (Figure~\ref{fig:state-sep}c). In round 1, the reader invalidates each candidate's \texttt{meta} line, executes a fence, and loads $(\texttt{tag}_1, \texttt{ident}_1)$ where $\texttt{ident}_1 = (\text{del}_1, \text{pub}_1)$, dropping any slot with $\text{del}_1 = 1$. In round 2, for surviving candidates only, it invalidates both raw vector lines, executes a fence, and reads the vector bytes to compute exact distances. In round 3, after completing the vector reads, it invalidates the survivors' \texttt{meta} lines, executes a fence, and re-reads $(\texttt{tag}_2, \texttt{ident}_2)$, rejecting any candidate whose tag changed, whose identity changed, or whose deleted bit became set. If drops leave fewer than $k$ validated slots, the loop fetches the next batch from the beam list without re-searching, then sorts survivors by exact distance to return the top $k$.

Under the publication order above, observing $\texttt{ident}_1 = \texttt{ident}_2 = (0, p)$ guarantees that the vector bytes read in round 2 belong to that live tag, eliminating the 400 to 921 invalid results per 1.9M queries seen without validation (\S\ref{sec:motiv-tolerate}). For $k = 10$ on SIFT, this three-round check touches only 40 device cache lines (10 \texttt{meta} reads, 20 vector reads, and 10 \texttt{meta} re-reads), compared with 18.7K to 50.8K invalidated lines per query for per-hop checks (\S\ref{sec:motiv-porting}). Its cost scales with $k$ rather than the update rate, adding a 1.97\% worst-cell median overhead on two CXL hosts and only 0.67\% QPS (0.7\% P99 latency) on the full 8-host engine, with zero invalid answers across 63.56M returned results.

\vspace{-10pt}
\subsection{Visibility Coordination}
\label{sec:vis-coord}
\label{sec:design2}\label{sec:design2:vis}\label{sec:design2:speed}\label{sec:design2:fwd}\label{sec:design2:leave}\label{sec:design2:order}  

State separation ensures that every returned answer is valid (\S\ref{sec:state-separation}), yet searches still lose recall if remote updates remain invisible in stale cached neighbor lists (\S\ref{sec:motiv-tolerate}). Without hardware cache coherence on CXL, Clearline coordinates visibility in software via on-demand refreshes on the search path and lightweight asynchronous maintenance on the update path.

\paragraph{Search-path visibility via changed bits and on-demand refresh.}
Leaving cached neighbor lists stale degrades recall as remote updates accumulate, whereas per-hop invalidations stall search (\S\ref{sec:motiv-porting}) and eager cross-host invalidations waste work since queries visit under 10\% of remotely modified lines (\S\ref{sec:motiv-tolerate}). \sysname{} therefore decouples change notification from cache-line invalidation (Figure~\ref{fig:vis-coord}a). Each host keeps a compact changed-bit bitmap in local DRAM with one bit per slot. When a host receives asynchronous change notifications from remote hosts (\S\ref{sec:selective}), it only sets the local changed bits for modified neighbor lists, issuing zero CXL invalidations or list reads. During beam search, before expanding a node $u$, the search thread checks $u$'s local changed bit. If the bit is clear, search reads $u$'s cached neighbor list directly. If the bit is set, search clears the bit, invalidates and reloads $u$'s neighbor list from CXL, and copies any missing PQ codes for $u$'s neighbors from their \texttt{meta} entries into local DRAM so PQ distance scoring stays accurate for newly inserted vectors. Refreshing lists strictly on access limits CXL invalidations to the small fraction of modified nodes actually visited, preserving search recall without per-hop invalidations.

\paragraph{Update-path visibility via forwarding, recycling, and sweeping.}
Making inserts and deletes visible quickly on CXL is equally challenging. Synchronous in-place delete repair (FreshVamana) rewrites an average of 72 incoming lists per delete and caps even lock-free throughput at 5.9\% of 30K updates/s (\S\ref{sec:motiv-porting}). Asynchronous batched merges (FreshDiskANN) avoid per-delete repair, yet full-index merge throughput reaches only $\sim$510 updates/s and shared insert buffers slow search by 23$\times$ (\S\ref{sec:motiv-porting}). \sysname{} avoids both bottlenecks by keeping deletes and inserts local to a few slots while repairing stale neighbor pointers lazily in the background (Figure~\ref{fig:vis-coord}b). On a delete, the owner marks the slot deleted in \texttt{meta} and writes substitute live neighbor IDs, chosen from the deleted node's own neighbors, into the slot's second vector line. The delete then returns immediately without scanning incoming lists, while any search landing on the deleted slot follows those substitute neighbors to keep routing toward live nodes. On an insert, the owner reuses a deleted slot from its range, flushes the new vector and initial neighbor list to CXL memory, publishes the fresh \texttt{meta} entry, and appends lock-free back-edges to its neighbors' lists without global pruning or full-index merges. In the background, a sweeper asynchronously scans neighbor lists, removes or replaces stale pointers to deleted slots, and trims overfull lists to keep graph degree bounded.
\usetikzlibrary{arrows.meta,positioning,calc,decorations.pathreplacing,patterns,fit,backgrounds}
\definecolor{exactfill}{HTML}{FBE1D3}
\definecolor{exactedge}{HTML}{B5532A}
\definecolor{hintfill}{HTML}{DCE9F8}
\definecolor{hintedge}{HTML}{2A5F9E}
\definecolor{poolfill}{gray}{0.93}
\definecolor{failred}{HTML}{C62828}
\tikzset{
  dg/.style={line width=0.6pt, >={Stealth[length=4pt,width=3pt]}, font=\footnotesize},
  box/.style={draw, line width=0.6pt, rounded corners=1.5pt, fill=white, inner sep=2pt, align=center},
  exact/.style={box, fill=exactfill, draw=exactedge},
  hint/.style={box, fill=hintfill, draw=hintedge},
  data/.style={box, fill=black!6},
  ring/.style={box, pattern=north east lines, pattern color=black!25},
  private/.style={draw, dashed, line width=0.6pt, rounded corners=3pt},
  pool/.style={draw, line width=0.6pt, rounded corners=3pt, fill=poolfill},
  lbl/.style={font=\scriptsize, inner sep=1pt},
  stepl/.style={font=\small, inner sep=0.5pt, fill=white},
}

\begin{figure}[t]
\centering
\resizebox{\columnwidth}{!}{%
\begin{tikzpicture}[dg, x=1cm, y=1cm]
  \tikzset{
    th/.style={box, font=\scriptsize, inner sep=2pt, align=center},
    ttl/.style={font=\scriptsize\bfseries, inner sep=1pt},
    pl/.style={font=\scriptsize\bfseries, inner sep=1pt, anchor=south west},
    stg/.style={draw=black!30, line width=0.5pt, rounded corners=2pt, fill=white},
    cell/.style={draw=hintedge, line width=0.55pt, fill=hintfill, minimum width=0.52cm,
                 minimum height=0.30cm, inner sep=0pt, font=\scriptsize},
    celld/.style={draw, line width=0.55pt, dashed, fill=white, minimum width=0.52cm,
                  minimum height=0.30cm, inner sep=0pt, font=\scriptsize},
  }

  \begin{scope}[yshift=2.68cm]
    \node[pl] at (0,2.32) {(a) search path (on-demand refresh)};

    \node[private, minimum width=6.25cm, minimum height=2.25cm, anchor=south west] at (0,0) {};
    \node[ttl, anchor=west] at (0.14,2.08) {Local Host (DRAM)};

    \node[pool, minimum width=3.05cm, minimum height=2.25cm, anchor=south west] at (7.15,0) {};
    \node[ttl, anchor=east] at (10.06,2.08) {Shared CXL Memory}; %

    \node[th, minimum width=1.55cm, minimum height=0.56cm] (bs) at (0.98,1.05)
      {\textbf{beam search}\\visits $u$};
    \node[hint, rounded corners=2pt, minimum width=1.55cm, minimum height=0.56cm,
          font=\scriptsize, align=center] (chk) at (3.03,1.05)
      {\textbf{changed[$u$]}\\check bit};
    \draw[->, line width=0.6pt] (bs.east) -- (chk.west);

    \node[hint, rounded corners=2pt, minimum width=1.60cm, minimum height=0.50cm,
          font=\scriptsize, align=center] (hit0) at (5.25,0.41)
      {\textbf{local cache}\\0 CXL reads};
    \draw[->, line width=0.6pt] (chk.south) |- (hit0.west)
      node[pos=0.76, above=1.5pt, lbl, font=\scriptsize\bfseries] {$= 0$};

    \node[exact, rounded corners=2pt, minimum width=1.60cm, minimum height=0.50cm,
          font=\scriptsize, align=center] (miss1) at (5.25,1.21)
      {\textbf{clear bit}\\refresh $u$};
    \draw[->, line width=0.6pt] (chk.east |- 0,1.21) -- (miss1.west)
      node[midway, above=1.5pt, lbl, font=\scriptsize\bfseries] {$= 1$};

    \foreach \i in {0,1,2} {
      \draw[ring, rounded corners=0pt, line width=0.5pt] (7.40+\i*0.85,1.48) rectangle ++(0.85,0.30);
    }
    \node[lbl, font=\scriptsize] at (8.675,1.32) {log ring (\S\ref{sec:selective})};
    \draw[->, dashed, line width=0.6pt] (7.40,1.63) -| (chk.north)
      node[pos=0.11, above=1.5pt, xshift=4pt, lbl, font=\scriptsize] {drain};

    \node[hint, rounded corners=0pt, minimum width=2.60cm, minimum height=0.34cm,
          font=\scriptsize] (cxllist) at (8.68,0.83) {slot $u$: neighbor list};
    \node[exact, rounded corners=0pt, minimum width=2.60cm, minimum height=0.34cm,
          font=\scriptsize] (cxlmeta) at (8.68,0.37) {\fld{meta}: missing PQ};
    \draw[<->, dashed, line width=0.6pt] (miss1.east) -- ++(0.65,0) |- (cxllist.west);
    \draw[->, dashed, line width=0.6pt] (cxlmeta.west) -| ($(miss1.east)+(0.65,0)$);
  \end{scope}

  \node[pl] at (0,2.16) {(b) update path (slot-level mechanisms for deleted slot $d$)};

  \draw[stg] (0.00,0.00) rectangle (3.12,2.08);
  \node[ttl] at (1.56,1.91) {1. Delete $d$ (Forward)};
  \node[lbl, font=\scriptsize, anchor=west] at (0.16,1.64) {slot $d$ in CXL:};
  \node[exact, rounded corners=0pt, minimum width=2.80cm, minimum height=0.32cm, font=\scriptsize]
    at (1.56,1.32) {\fld{meta}: $\text{del}{=}1$ (flush)};
  \node[data,  rounded corners=0pt, minimum width=2.80cm, minimum height=0.32cm, font=\scriptsize]
    at (1.56,0.92) {vec line 2: sub-nbrs $b_1, b_2$};
  \node[lbl, font=\scriptsize, align=center] at (1.56,0.36) {0 referrer writes (O(1))\\search routes via line 2};

  \draw[->, line width=0.7pt] (3.16,1.04) -- (3.50,1.04);

  \draw[stg] (3.54,0.00) rectangle (6.66,2.08);
  \node[ttl] at (5.10,1.91) {2. Insert $n$ (Recycle)};
  \node[lbl, font=\scriptsize, anchor=west] at (3.70,1.64) {reuse slot $d$ for $n$:};
  \node[exact, rounded corners=0pt, minimum width=2.80cm, minimum height=0.32cm, font=\scriptsize]
    at (5.10,1.32) {\fld{meta}: $(0, p{+}1)$};
  \node[data,  rounded corners=0pt, minimum width=1.35cm, minimum height=0.32cm, font=\scriptsize]
    at (4.38,0.92) {vec $n$};
  \node[hint,  rounded corners=0pt, minimum width=1.35cm, minimum height=0.32cm, font=\scriptsize]
    at (5.82,0.92) {list $n$};
  \node[lbl, font=\scriptsize, align=center] at (5.10,0.36) {+ lock-free back-edges\\no full-index merge};

  \draw[->, dashed, line width=0.7pt] (6.70,1.04) -- (7.04,1.04);

  \draw[stg] (7.08,0.00) rectangle (10.20,2.08);
  \node[ttl] at (8.64,1.91) {3. Background (Sweep)};
  \node[lbl, font=\scriptsize, anchor=west] at (7.24,1.64) {referrer's list:};
  \node[cell]  (c1) at (7.92,1.32) {$x$};
  \node[celld] (c2) at (8.44,1.32) {$d$};
  \node[cell]  (c3) at (8.96,1.32) {$y$};
  \node[cell]  (e1) at (7.92,0.72) {$x$};
  \node[cell, fill=hintedge!35, font=\scriptsize\bfseries] (e2) at (8.44,0.72) {$b$};
  \node[cell]  (e3) at (8.96,0.72) {$y$};
  \draw[->, line width=0.55pt] (c2.south) -- (e2.north);
  \node[lbl, font=\scriptsize, anchor=west] at (9.10,1.02) {swap};
  \node[lbl, font=\scriptsize, align=center] at (8.64,0.34) {clean stale $d$ lazily\\trim list if $> R$};
\end{tikzpicture}}
\vspace{-10pt}
\caption{Visibility coordination. (a) Search path refreshes marked slots (changed bit $=1$) from CXL, keeping unmodified visits in DRAM ($=0$). (b) Update path decouples O(1) delete forwarding, slot recycling, and background sweeping.} %
\label{fig:vis-coord}
\label{fig:f09}
\label{fig:f10}
\end{figure}
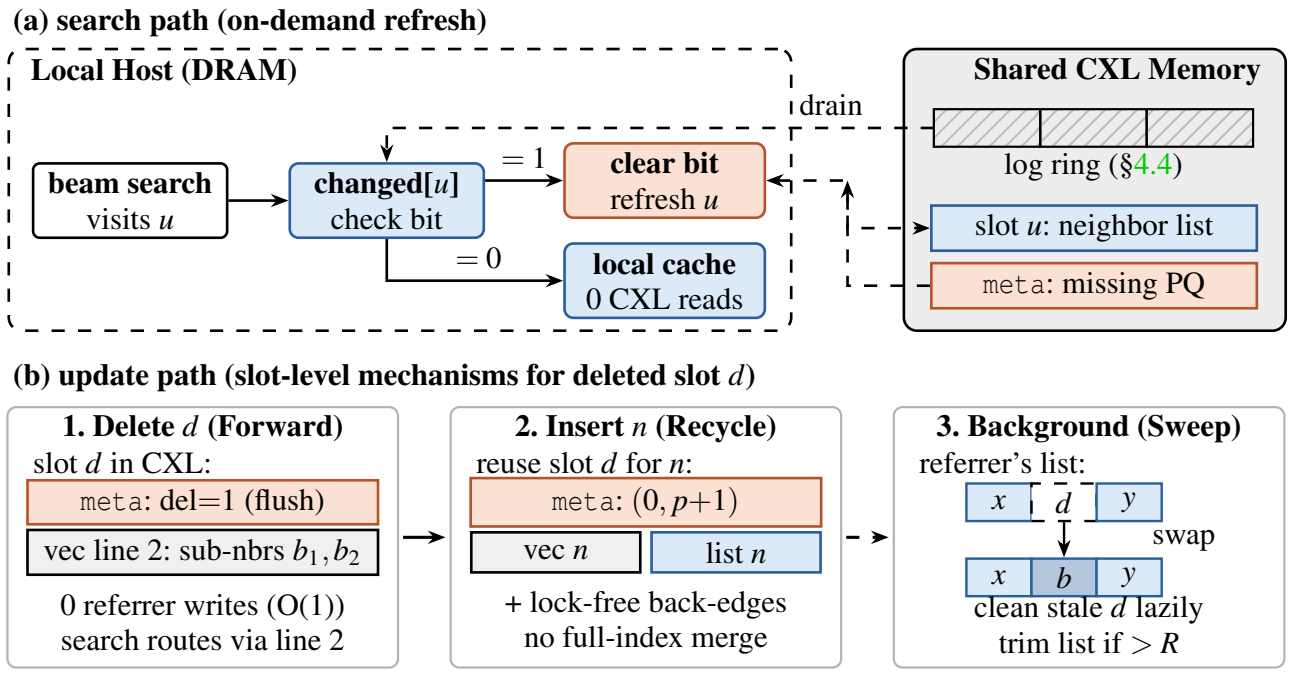

\paragraph{Memory footprint and edge-case handling.}
Both visibility mechanisms add minimal memory overhead and remain safe under concurrent updates. At 100M vectors, each host's local changed-bit bitmap occupies only 12.5\,MB (one bit per slot), and storing up to eight substitute neighbor IDs inside a deleted slot's second vector line requires zero extra CXL space. If a substitute neighbor stored in a deleted slot is itself deleted later, a search stepping onto it follows that slot's substitute line or continues from other candidates in its beam queue while the background sweeper gradually shortens such chains. When a new insert recycles a deleted slot, stale incoming edges naturally point to a live slot again, while the incremented publish ID and final-$k$ validation (\S\ref{sec:state-separation}) prevent any concurrent search from confusing the new vector with the deleted record.

\vspace{-10pt}
\subsection{Selective Change Processing}
\label{sec:selective}
\label{sec:sel-proc}\label{sec:design3} %

Under visibility coordination (\S\ref{sec:vis-coord}), each modified neighbor list triggers asynchronous notifications to the other $H - 1$ hosts, causing cross-host notification work to grow with cluster size.
Specifically, carrying full update payloads (PQ codes or neighbor lists) forces every host to copy data from all $H - 1$ peers even though queries visit under 10\% of modified lines (\S\ref{sec:motiv-tolerate}), while logging every background sweep (\S\ref{sec:vis-coord}) turns each delete cleanup into dozens of remote notifications.
Draining these streams competes with local updates for CPU and CXL bandwidth, dropping per-host update throughput across eight hosts on SIFT100M to 56\% of standalone throughput.
Selective change processing curbs this overhead by shrinking each notification's payload and suppressing notifications for background edits that preserve search reachability.

\paragraph{Per-owner log rings and compact change metadata.}
To deliver change notifications across hosts without cross-host RPCs or locks, \sysname{} passes them through shared CXL memory using circular log rings (Figure~\ref{fig:selective}a). Rather than sharing one global ring across all hosts, which would require locks or risk write-back clobbering without CXL atomics, \sysname{} allocates one dedicated single-writer circular log ring per host. Only the owner host appends entries to its ring and flushes its tail index to CXL memory (\texttt{clwb} and \texttt{sfence}), eliminating cross-host write contention. Each remote host tracks its own read cursor in local DRAM, asynchronously invalidating and reading new entries from each of the $H - 1$ peer rings up to their flushed tails. 

To keep both CXL traffic and drain work minimal, each log entry stores only compact change metadata, consisting of the update type and the IDs of modified neighbor lists, with zero vector, PQ, or neighbor-list payloads. Draining a remote ring therefore reads only compact log entries to update local changed bits (\S\ref{sec:vis-coord}), avoiding CXL payload reads until queries actually visit those nodes.

\usetikzlibrary{arrows.meta,positioning,calc,decorations.pathreplacing,patterns,fit,backgrounds}
\definecolor{exactfill}{HTML}{FBE1D3}
\definecolor{exactedge}{HTML}{B5532A}
\definecolor{hintfill}{HTML}{DCE9F8}
\definecolor{hintedge}{HTML}{2A5F9E}
\definecolor{poolfill}{gray}{0.93}
\definecolor{failred}{HTML}{C62828}
\tikzset{
  dg/.style={line width=0.6pt, >={Stealth[length=4pt,width=3pt]}, font=\footnotesize},
  box/.style={draw, line width=0.6pt, rounded corners=1.5pt, fill=white, inner sep=2pt, align=center},
  exact/.style={box, fill=exactfill, draw=exactedge},
  hint/.style={box, fill=hintfill, draw=hintedge},
  data/.style={box, fill=black!6},
  ring/.style={box, pattern=north east lines, pattern color=black!25},
  private/.style={draw, dashed, line width=0.6pt, rounded corners=3pt},
  pool/.style={draw, line width=0.6pt, rounded corners=3pt, fill=poolfill},
  lbl/.style={font=\scriptsize, inner sep=1pt},
  stepl/.style={font=\small, inner sep=0.5pt, fill=white},
}

\begin{figure}[t]
\centering
\begin{tikzpicture}[dg, x=1cm, y=1cm]
  \tikzset{
    th/.style={box, font=\scriptsize, inner sep=1.5pt, align=center},
    ttl/.style={font=\scriptsize\bfseries, inner sep=1pt},
    pl/.style={font=\scriptsize\bfseries, inner sep=1pt, anchor=south west},
    rec/.style={draw, line width=0.55pt, fill=white, minimum height=0.38cm, inner sep=0pt,
                font=\scriptsize, anchor=west},
    cell/.style={draw=hintedge, line width=0.55pt, fill=hintfill, minimum width=0.48cm,
                 minimum height=0.30cm, inner sep=0pt, font=\scriptsize},
    celld/.style={draw, line width=0.55pt, dashed, fill=white, minimum width=0.48cm,
                  minimum height=0.30cm, inner sep=0pt, font=\scriptsize},
  }

  \begin{scope}[yshift=3.22cm]
    \node[pl] at (0,2.14) {(a) per-owner single-writer log ring and compact metadata};

    \node[private, minimum width=2.05cm, minimum height=2.06cm, anchor=south west] at (0,0) {};
    \node[ttl] at (1.025,1.89) {owner $h$};
    \node[th, minimum width=1.78cm, minimum height=0.54cm] (aact) at (1.025,1.22)
      {logged edit\\(list $u$)};
    \node[lbl, font=\scriptsize, align=center] at (1.025,0.40)
      {1 writer (lock-free)\\flush tail};

    \node[pool, minimum width=3.10cm, minimum height=2.06cm, anchor=south west] at (2.75,0) {};
    \node[ttl] at (4.30,1.89) {Shared CXL Memory (ring $h$)}; %
    \node[rec, minimum width=0.69cm] (ar1) at (2.92,1.22) {ins $u$};
    \node[rec, minimum width=0.69cm] (ar2) at (3.61,1.22) {trim};
    \node[rec, minimum width=0.69cm] (ar3) at (4.30,1.22) {swp};
    \node[rec, ring, rounded corners=0pt, minimum width=0.69cm] (afr) at (4.99,1.22) {};
    \draw[line width=1.1pt] (4.99,0.99) -- (4.99,1.45);
    \node[lbl, font=\scriptsize] at (4.99,1.58) {tail};
    \node[lbl, font=\scriptsize, align=center] at (4.30,0.44)
      {compact metadata only\\no vector / PQ / list};

    \node[private, minimum width=1.95cm, minimum height=2.06cm, anchor=south west] at (6.45,0) {};
    \node[ttl] at (7.425,1.89) {host $j$ ($\times H{-}1$)};
    \node[th, minimum width=1.68cm, minimum height=0.44cm] (acur) at (7.425,1.22)
      {cursor $j$ (drain)};
    \node[hint, rounded corners=2pt, minimum width=1.68cm, minimum height=0.40cm, font=\scriptsize]
      (acb) at (7.425,0.44) {\textbf{changed[$u$]}$=1$};
    \draw[->, line width=0.55pt] (acur.south) -- (acb.north);

    \draw[->, line width=0.6pt] (aact.east) -- (ar1.west)
      node[midway, above=1.5pt, lbl, font=\scriptsize] {append};
    \draw[->, dashed, line width=0.6pt] (afr.east) -- (acur.west)
      node[midway, above=1.5pt, lbl, font=\scriptsize] {read};
  \end{scope}

  \node[pl] at (0,2.82) {(b) route-preserving (silent) vs. non-route-preserving (logged)};

  \node[private, minimum width=2.05cm, minimum height=2.76cm, anchor=south west] at (0,0) {};
  \node[ttl] at (1.025,2.59) {owner $h$};
  \node[th, minimum width=1.80cm, minimum height=0.52cm] (btop) at (1.025,2.02)
    {sweep $d \to b$\\($b$ in sub-nbrs)};
  \node[lbl, font=\scriptsize, text=failred] at (1.025,1.50) {\ding{55}\ silent (no log)};
  \node[exact, dashed, rounded corners=2pt, minimum width=1.80cm, minimum height=0.62cm,
        font=\scriptsize, align=center] (bbot) at (1.025,0.48)
    {non-route-pres.\\(recycle/trim/ins)};

  \node[pool, minimum width=3.10cm, minimum height=2.76cm, anchor=south west] at (2.75,0) {};
  \node[ttl] at (4.30,2.59) {Shared CXL Memory}; %
  \node[lbl, font=\scriptsize, anchor=west] at (2.86,2.02) {list $u$:};
  \node[cell] (bp) at (4.24,2.02) {$p$};
  \node[cell, fill=hintedge!35, font=\scriptsize\bfseries] (bb) at (4.74,2.02) {$b$};
  \node[cell] (bq) at (5.24,2.02) {$q$};
  \node[data, rounded corners=0pt, minimum width=2.84cm, minimum height=0.38cm, font=\scriptsize]
    (bl2) at (4.30,1.24) {slot $d$ line 2: sub-nbr $b$};
  \draw[->, line width=0.5pt] (4.74,1.43) -- (bb.south)
    node[midway, right=2pt, lbl, font=\scriptsize] {gets $b$};
  \node[lbl, font=\scriptsize] at (4.30,0.80) {ring $h$};
  \foreach \i in {0,1,2} {
    \draw[ring, rounded corners=0pt, line width=0.5pt] (3.62+\i*0.64,0.32) rectangle ++(0.64,0.32);
  }

  \node[private, minimum width=1.95cm, minimum height=2.76cm, anchor=south west] at (6.45,0) {};
  \node[ttl] at (7.425,2.59) {host $j$ (stale)};
  \node[cell]  (bp2) at (6.92,2.02) {$p$};
  \node[celld] (bd2) at (7.42,2.02) {$d$};
  \node[cell]  (bq2) at (7.92,2.02) {$q$};
  \node[th, minimum width=1.68cm, minimum height=0.40cm] (bsrch) at (7.425,1.24) {beam search};
  \draw[->, line width=0.5pt] (bsrch.north) -- (bd2.south)
    node[midway, right=2pt, lbl, font=\scriptsize] {hits $d$};
  \node[lbl, font=\scriptsize, align=center] (bdr) at (7.425,0.48) {drain \&\\refresh $u$};

  \draw[->, line width=0.6pt] (btop.east) -- (2.75,2.02)
    node[midway, above=1.5pt, lbl, font=\scriptsize] {write};
  \draw[<->, dashed, line width=0.6pt] (bl2.east) -- (bsrch.west)
    node[midway, above=1.5pt, lbl, font=\scriptsize, align=center] {reads\\$b$};
\draw[->, dashed, line width=0.6pt] (bbot.east) -- (3.62,0.48)
    node[pos=0.32, above=1.5pt, lbl, font=\scriptsize] {\ding{51}\ log};
  \draw[->, dashed, line width=0.55pt] (5.54,0.48) -- (bdr.west);
\end{tikzpicture}
\vspace{-10pt}
\caption{Selective change processing. (a) Single-writer log rings propagate compact metadata into remote changed bits. (b) Route-preserving sweeps stay silent via forwarding from $d$'s line~2, while non-route-preserving edits log to ring~$h$.} %
\label{fig:selective}
\label{fig:f17}
\label{fig:f18}
\end{figure}
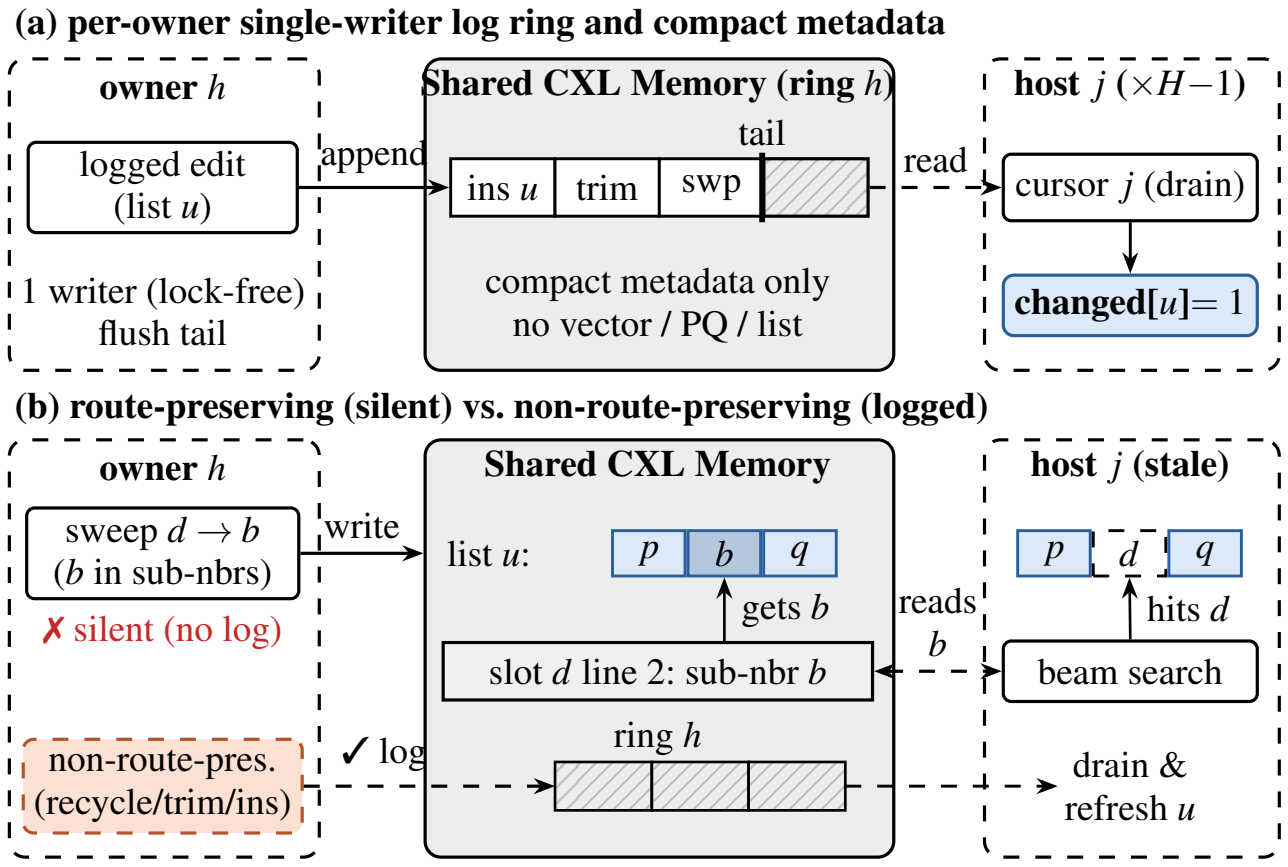

\paragraph{Silent route-preserving sweeps.}
Compact log entries shrink each notification, yet background sweeping (\S\ref{sec:vis-coord}) touches dozens of neighbor lists per deleted slot and would still saturate remote draining if every cleaned list were logged. \sysname{} therefore splits graph edits into two cases based on whether stale remote caches can still reach the updated neighbors through forwarding (Figure~\ref{fig:selective}b). 

In the route-preserving case, the sweeper replaces a deleted slot $d$ in neighbor list $u$ with a live neighbor $b$ that is already reachable through $d$'s substitute-neighbor line (or a chain of substitute lines).
A remote host holding the stale cached list pointing to $d$ still reaches $b$ by forwarding through $d$'s second vector line (\S\ref{sec:vis-coord}).
Since search reachability stays intact while the forwarding path holds, the sweeper writes the cleaned list $u$ to CXL silently and appends no log entry.
If a later insert recycles $d$ before $u$ is refreshed, a host with a stale copy of $u$ may follow the edge to the newly inserted vector and miss $b$.
Selecting a deleted slot encountered during the insert's search is a heuristic for keeping the stale edge useful, while final-$k$ validation still protects result validity (\S\ref{sec:eval-breakdown} evaluates this recall trade-off under hot churn).

In the non-route-preserving case, a stale remote cache cannot reach the updated neighbors through forwarding. This happens during sweeping when the sweeper inserts a replacement neighbor outside $d$'s substitute chain (for instance, after $d$ has been recycled) or trims edges from an overfull list. It also happens on every insert, which adds new back-edges to a newly inserted vector. In all such cases, the host writes the updated list $u$ to CXL and appends a compact metadata entry for $u$ to its owner log ring so remote hosts mark $u$'s changed bit and refresh $u$ on access.

\vspace{-10pt}
\subsection{Correctness}
\label{sec:correctness}
\vspace{-5pt}
Under non-coherent shared CXL memory without cross-host atomics, \sysname{} enforces two core correctness invariants while confining all remaining mechanisms to search quality.

\paragraph{Invariant 1 (Exact-state integrity).}
No tag, identity, PQ code in \texttt{meta}, or live vector byte is ever silently clobbered by another host's cache-line write-back. Cache-line isolation (\S\ref{sec:state-separation}) enforces this property by assigning disjoint slot ranges per owner, ensuring every 64\,B \texttt{meta} line and raw vector line has strictly one writer.

\paragraph{Invariant 2 (Returned-result validity).}
Every returned result was live during the query's final-$k$ check, and its exact distance matches vector bytes belonging to that tag.
Flush-ordered publication via single 8\,B aligned \texttt{ident} stores and three-round fenced validation (\S\ref{sec:state-separation}) jointly enforce this property, since observing identical $(0, p)$ before and after reading the invalidated vector guarantees that \texttt{tag} and vector bytes were flushed while $\text{del} = 1$ and remained unchanged mid-read, even when unflushed stores stay private or uninvalidated reads return stale lines.

\paragraph{Quality-only mechanisms.}
Neighbor-list edits, stale local caches, substitute-neighbor forwarding, background sweeping, and log-ring draining (\S\ref{sec:vis-coord}, \S\ref{sec:selective}) affect only traversal speed and recall. Searches range-check read slot IDs and still validate every returned candidate under Invariant~2, so stale hints or missed notifications never produce invalid answers.

\vspace{-10pt}
\section{Implementation}
\label{sec:impl}
\vspace{-5pt}
\paragraph{Codebase, memory mapping, and search kernels.}
\sysname{} is a standalone C++ engine ($\sim$17.5K non-blank lines for the index and runtime, plus 1.1K for the private-cache model, \S\ref{sec:eval-fidelity}) over DiskANN-built Vamana graphs ($R = 96$, $L = 128$) and PQ codes without depending on DiskANN's codebase. We used coding agents to assist with implementation and evaluation scripts and generative AI tools for language editing, with all outputs reviewed and verified by the authors.
Each host process maps CXL~2.0 via Linux Device-DAX, keeps private hints in local DRAM, and pins threads to one socket.
Each slot uses a packed 32\,B DRAM hint on 2\,MiB pages for 20\,B PQ (larger on DEEP, holding PQ code, changed bits, node-cache index, and publish-ID hint), paired with 32-ahead prefetching, per-hop candidate merging, and SIMD four-way batched PQ scoring.

\paragraph{Cache control and concurrency safeguards.}

Every timed run uses \texttt{clflushopt} (for both \texttt{clwb} write-backs and invalidations) and fences for cache maintenance while leaving hint reads as plain loads.
Three safeguards handle cache races.
First, writers invalidate and fence target list lines before partial stores so stale evictions cannot overwrite peers' entries.
Second, local per-slot delete and in-flight invalidation counters prevent reads during invalidation or delayed live marks overwriting deletes.
Third, each reader publishes its ring cursor on a single-writer line, and if stalled for $T = 2$\,s, the writer skips it and the returning reader refreshes hints from \texttt{meta} before advancing.

\paragraph{Log batching, polling, and sweeper pacing.}
Each flushed batch appends one deduplicated change set to the owner's log ring before updating its tail (12\,B/change, 4\,B/list ID).
Update threads drain peer rings between operations with bounded idle polling and a timer fallback, while each beam-search step invalidates all marked frontier lines under one fence.
The background sweeper scans owned lists in windows prioritizing heavily deleted lists, re-reads each swap's base, and applies a 5\,ms local grace window against concurrent recycling.

\vspace{-10pt}
\section{Evaluation}
\label{sec:eval}
\vspace{-5pt}

Our evaluation examines \sysname{}'s update and search throughput against CXL baselines and local DRAM (\S\ref{sec:eval-overall}), multi-day churn stability (\S\ref{sec:eval-stability}), mechanism ablation, CPU cost, and visibility latency (\S\ref{sec:eval-breakdown}), and scaling, resource efficiency, and correctness without hardware coherence (\S\ref{sec:eval-scaling}).

\vspace{-10pt}
\subsection{Experimental Setup}
\label{sec:eval-setup}
\label{sec:eval:setup} %

\paragraph{Hardware and emulated hosts.}
We evaluate on a Giga Computing G493-ZB0 server with two 16-core AMD EPYC 9115 CPUs (386\,GB DDR5/socket) and a SMART Modular CXL~2.0 Type-3 expander (256\,GiB DRAM) attached directly to socket~0 over PCIe Gen5 x8 via Linux Device-DAX ($\sim$250\,ns read latency, 23--26\,GB/s bandwidth).
Emulated hosts run as separate processes pinned to two socket-0 cores each (one search thread and one update, drain, and sweep thread, with socket~1 idle), keeping private DRAM state and executing all non-coherent cache write-backs, fences, and invalidations (\S\ref{sec:impl}).
In short, this single-server expander testbed measures performance (with \S\ref{sec:eval-scaling} normalizing host scaling against an unshared host to isolate software overhead), while our private-cache model separately tests correctness with cross-host coherence disabled.

\paragraph{Datasets, workload, and metrics.}
We use SIFT100M, DEEP100M, and SPACEV100M (the first $10^8$ vectors and standard query sets, with 32\,B PQ codes for DEEP and 20\,B for the others). Following SPFresh~\cite{spfresh}, each simulated day deletes 1\% of live vectors and inserts an equal number from a disjoint pool while all hosts search concurrently, using a 1:10 update-to-search ratio by default alongside 1:5 and 1:1 sweeps. Recall@10 is measured against exact ground truth over each day's live set, with every system using the smallest beam width $L$ reaching 0.95 recall on day~0 ($L = 90$ for \sysname{} on SIFT100M). Unless noted otherwise, all throughputs are aggregates across all emulated hosts. We report update capacity (unpaced aggregate update rate alongside closed-loop searches), search capacity (QPS at that point), keep-up rate (the highest offered update rate sustained at recall@10 $\ge 0.95$ and P99 $\le 5$\,ms), P50/P99 latency, and needed 64\,B CXL lines per operation.

\paragraph{Baselines.}
All baselines share our Vamana graph ($R = 96$, $L = 128$), PQ codes, per-host cores (one search, one update), and 24\,GB node-cache budget, replacing only missing CXL~2.0 atomics with a single-host lock service (with hnswlib additionally evaluated on SIFT100M in Figure~\ref{fig:teaser} and \S\ref{sec:motiv-porting}).
On CXL, we evaluate \texttt{Shards} (Milvus-style all-shard probing, one writer/shard), \texttt{Replicas} (Node-Replication DRAM copies over a CXL log, capped at $H = 4$ by host DRAM), \texttt{FreshDiskANN} and \texttt{OdinANN} (shared graph with FreshVamana or per-record locks, lazy deletion, and consolidation), \texttt{IP-DiskANN} (in-place delete repair), and \texttt{CXL-ANNS+upd} (FreshVamana updates on CXL-ANNS's layout), alongside local-DRAM references \texttt{FreshDiskANN-DRAM} and \texttt{Clearline-DRAM}.

\vspace{-10pt}
\subsection{Overall Performance Comparison}
\label{sec:eval-overall}
\label{sec:eval-prior}\label{sec:eval:prior}\label{sec:eval-search}\label{sec:eval:search}

\begin{figure}[t] %
\centering
\includegraphics[width=\columnwidth]{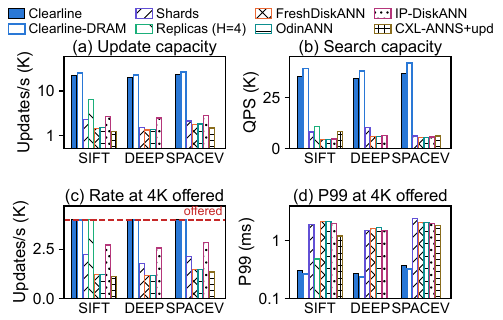}
\vspace{-10pt} %
\caption{Eight-host performance across three 100M datasets at 0.95 recall, with (c, d) at 4K updates/s offered. Replicas run at $H=4$ on SIFT only, and CXL-ANNS+upd exceeds device capacity on DEEP.} %
\label{fig:keepup}
\label{fig:eval-overall}
\end{figure}

\paragraph{Update throughput and keep-up across workload ratios.}
Figure~\ref{fig:eval-overall} summarizes eight-host performance across all three 100M datasets.
On SIFT100M, \sysname{} sustains paced keep-up rates of 3,052 updates/s at a 1:10 update-to-search ratio, 5,960 at 1:5, and 18,190 at 1:1 (recall@10 $> 0.95$, P99 $< 5$\,ms), whereas every prior CXL baseline falls below 1,000 updates/s at 1:10.
\texttt{Shards} becomes query-bound from probing all eight shards, while shared-graph ports stall on cross-host lock round trips and synchronous delete repair.
Combining lock-free inserts, O(1) substitute-neighbor deletes, and compact single-writer log rings (\S\ref{sec:vis-coord}, \S\ref{sec:selective}), \sysname{} reaches 22,661 updates/s unpaced on SIFT100M versus 1,218 to 2,646 across CXL baselines.
On DEEP100M and SPACEV100M, it sustains 3,052 and 3,815 updates/s at 1:10 (13.5$\times$ and 11.1$\times$ \texttt{Shards}'s capacity), delivering 8.6$\times$ to 18.6$\times$ higher update capacity than the CXL baselines overall.

\paragraph{Comparison against local DRAM.}
Comparing against local DRAM confirms that the performance gap stems from the coordination method rather than the CXL medium. \texttt{FreshDiskANN-DRAM} reaches only 4,226 updates/s on SIFT100M and still falls below 1,000 updates/s at 1:10. In contrast, \texttt{Clearline-DRAM} sustains 3,815 updates/s at 1:10 and 25,615 updates/s in unpaced capacity. With local DRAM hints absorbing most distance evaluations and on-access refreshes limiting CXL invalidations, \sysname{} on CXL retains 88\% of that DRAM update capacity (22,661 updates/s) and 91\% of its search capacity. Under static single-host search (15 threads), \sysname{} on CXL stays within 3.5\% of \texttt{Clearline-DRAM} across all recall targets.

\begin{figure}[t]
\centering
\includegraphics[width=\columnwidth]{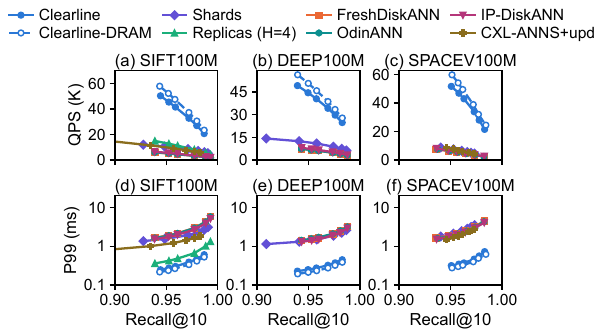}
\vspace{-10pt} %
\caption{Search QPS (top) and P99 latency (bottom, log scale) vs.\ recall@10 under 1:10 updates ($H=8$, day~1). Replicas run at $H=4$ on SIFT only, and CXL-ANNS+upd exceeds device capacity on DEEP.} %
\label{fig:recall-qps}
\label{fig:eval-search}
\end{figure}

\paragraph{Search throughput and latency under concurrent updates.}
Figure~\ref{fig:eval-search} plots recall@10 against search QPS and P99 latency under 1:10 updates on day~1. Sharing a single graph copy eliminates eight-shard fan-out, while state separation (\S\ref{sec:state-separation}) removes per-hop invalidations and insert-buffer scans. At recall@10 of 0.95 on SIFT100M, \sysname{} serves 46,878 QPS, outperforming \texttt{Shards} by 4.4$\times$ and \texttt{FreshDiskANN} by 9$\times$, with P50 and P99 latencies of 231\,$\mu$s and 336\,$\mu$s (within 1.14$\times$ of \texttt{Clearline-DRAM}). On DEEP100M and SPACEV100M, \sysname{} sustains 44,309 QPS and 51,673 QPS at 0.95 recall under concurrent updates.

\vspace{-10pt}
\subsection{Long-Term Stability Under Churn}
\label{sec:eval-stability}
\label{sec:eval-days}\label{sec:eval:updates}

\begin{figure}[t]
\centering
\includegraphics{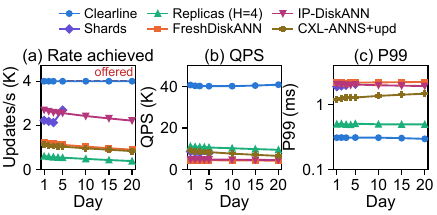}
\vspace{-5pt} %
\caption{20-day churn (SIFT100M, $H=8$, 4K updates/s offered). Replicas run at $H=4$.} %
\label{fig:days}
\label{fig:eval-days}
\end{figure}

Figure~\ref{fig:eval-days} tracks 20 days of 1\% daily churn at eight hosts on SIFT100M under 4,000 updates/s offered alongside closed-loop searches (unlike the 1:10 paced sweep in \S\ref{sec:eval-overall}). \sysname{} sustains all 4,000 updates/s every day with steady QPS, flat 0.30--0.31\,ms P99 latency, and recall@10 above 0.95 across all 20 days. In contrast, \texttt{Shards} (2,218 updates/s on day~1) and \texttt{FreshDiskANN} (1,205 updates/s on day~1) fall behind immediately and never approach the 4,000 updates/s target over the 20-day run, while \texttt{Replicas} ($H=4$) keeps up on day~1 before stalling all traffic for 47 minutes per consolidation ($\sim$600 updates/s amortized). Over 20 days at two hosts, \sysname{}'s recall drift (1.07\,pp) stays slightly below in-place delete repair (1.15\,pp), confirming that gradual aging comes from dataset turnover rather than CXL coordination.
\begin{figure}[t]
\centering
\includegraphics{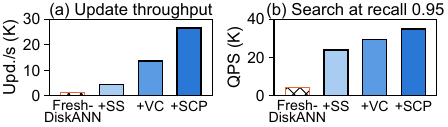}
\vspace{-5pt} %
\caption{Design ablation (SIFT100M, $H=8$, one fresh-index day per bar) from FreshDiskANN to full \sysname{}.} %
\label{fig:ablation}
\label{fig:eval-ablation}
\end{figure}

\vspace{-10pt}
\subsection{Performance Breakdown and Ablation}
\label{sec:eval-breakdown}
\label{sec:eval:ablation}\label{sec:eval-gains}

\paragraph{Mechanism ablation.}
Figure~\ref{fig:eval-ablation} isolates each design pillar at eight hosts on SIFT100M across one unpaced day on a fresh day-0 index per bar (hence higher than the multi-day capacity in \S\ref{sec:eval-overall}).
Starting from \texttt{FreshDiskANN} on our layout (exact pool state, lock service, eager updates) yields 1,455 updates/s and 4,426 QPS.
Adding state separation (+SS, \S\ref{sec:state-separation}) lifts search 5.4$\times$ to 24,000 QPS by confining exact checks to the final $k$ results, yet locks and eager updates cap writes near 4,500 updates/s.
Adding visibility coordination (+VC, \S\ref{sec:vis-coord}) triples updates to 13,679 updates/s and raises search to 29,399 QPS via lock-free inserts, O(1) forwarding deletes, and changed-bit refreshes.
Finally, selective change processing (+SCP, \S\ref{sec:selective}) doubles updates to 26,604 updates/s (34,955 QPS), as metadata-only rings and silent sweeps slash $H - 1$ draining tax.

\paragraph{Cost of exactness.}
Disabling final-$k$ validation for one day at eight hosts under 4,000 updates/s confirms that exactness is nearly free. Confining invalidated reads to the final $k$ candidates (40 device lines for $k = 10$) costs only 0.67\% of search QPS and 0.7\% of P99 latency, while eliminating all invalid answers (zero in 63.6M with validation on, versus five deleted answers in 20.7M with it off).

\begin{figure}[t]
\centering
\includegraphics[width=\columnwidth]{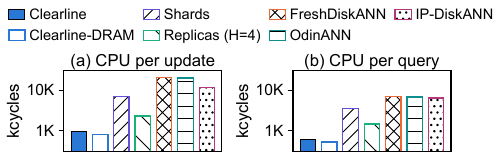}
\vspace{-10pt}
\caption{Working-core CPU kilocycles per update and per query (SIFT100M, $H=8$, log scale).} %
\label{fig:cpu-vis}
\label{fig:eval-cpu}
\end{figure}

\begin{figure}[t]
\centering
\includegraphics{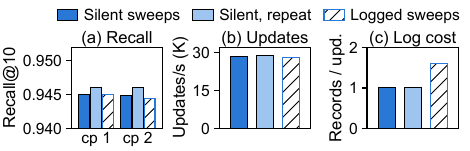}
\vspace{-5pt} %
\caption{Silent vs.\ logged sweeps under hot churn (SIFT100M, $H=8$, 100K hot deletes, 11.8\% of search traffic). Recall is measured before (cp~1) and after (cp~2) slot reuse.} %
\label{fig:eval-hotchurn}
\end{figure}

\paragraph{Silent sweeps under hot churn.}
Figure~\ref{fig:eval-hotchurn} stresses the route-preserving case of selective change processing (\S\ref{sec:selective}) at eight hosts on SIFT100M by deleting 100K hot nodes carrying 11.8\% of search expansions, reinserting same-owner vectors into freed slots while referring lists stay cached remotely (40.8\% of references come from cached lists), and measuring recall@10 on 1,999 nearby queries.
Against a build that logs every cleaned list, silent sweeps yield identical localized recall before slot reuse (94.51\% in both) and differ by only 0.04\,pp after reuse, within the 0.12\,pp variation between repeated silent runs, even while reusing 5$\times$ more slots (15,943 vs.\ 3,199 per million inserts) under stale cached referrers.
Logging route-preserving sweeps therefore buys no recall while increasing ring writes to 1.6 records per update (vs.\ 1.0) and raising peak ring occupancy by 81\%, with day-1 update capacity unchanged (0.99$\times$).

\paragraph{Why not delegate remote edits to owners.}
A strong lock-free alternative to direct remote back-edges is batched owner delegation, where each host queues $(\text{list}, \text{slot})$ pairs into per-owner inbox rings in CXL for local application.
In paired alternating fresh-day runs at eight hosts on SIFT100M, delegation lowers saturated update capacity by 10\% (25.2K vs.\ 27.9K updates/s, 0.2\% noise) at matched search capacity ($\sim$35.5K QPS), P99 query latency ($\sim$340\,$\mu$s), and recall@10 (0.958).
Under a matched offered load and trace, time to first remote search hit is identical (7.3\,ms P99 in both), as queries reach a new vector through any single applied edge, masking the 8.7\,ms P99 queue delay.
Since both designs modify the same 31.2 lists per insert, delegation adds inbox ring traffic and 35 extra fences per insert (32 from polling over a 95-fence baseline), confirming that direct hint edits simplify the runtime and sustain higher update throughput.

\paragraph{CPU per operation.}
In Figure~\ref{fig:eval-cpu} (eight hosts, SIFT100M), \sysname{} spends 955 kilocycles per update and 616 per query, within 1.2$\times$ of \texttt{Clearline-DRAM} (800 and 524).
Avoiding shard fan-out and shard-wide rewrites saves 7.3$\times$ update and 5.7$\times$ query cycles over \texttt{Shards}, while eliminating lock round trips and 72-list delete repair cuts update cycles by 12$\times$ to 22$\times$ and query cycles by $\sim$11$\times$ over lock-based CXL ports.
Across the 20-day churn (\S\ref{sec:eval-stability}), forwarding and bounded sweeping keep per-update CPU flat at 225 to 228\,$\mu$s versus 336 to 436\,$\mu$s for in-place repair.

\paragraph{Visibility latency.}
Lock-free single-writer log rings and bounded-rate draining (\S\ref{sec:selective}, \S\ref{sec:impl}) expose remote updates in milliseconds without synchronous cross-host pushes. At eight hosts on SIFT100M, remote inserts and deletes become visible after a median of 2.3\,ms and P99 of 7.1\,ms, with 99.97\% applied within the 1\,s freshness target (\S\ref{sec:overview}). Two and four hosts achieve 2.7\,ms and 2.4\,ms medians, DEEP100M achieves 2.3\,ms median and 6.6\,ms P99, and SPACEV100M achieves 2.3\,ms median and 52.9\,ms P99 (99.93\% within 1\,s).

\vspace{-10pt}
\subsection{Scalability and Correctness}
\label{sec:eval-scaling}
\label{sec:eval:hosts}

\begin{figure}[t]
\centering
\includegraphics{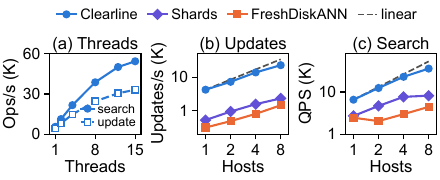}
\vspace{-5pt} %
\caption{Thread scaling on one host (a) and multi-host scaling (b, c) on SIFT100M (dashed is linear from $H=1$).} %
\label{fig:scaling}
\label{fig:eval-scaling}
\end{figure}

\paragraph{Thread and host scaling.}
On one host (Figure~\ref{fig:eval-scaling}a, SIFT100M), search scales from 5,538 QPS at one thread to 54,303 QPS at fifteen threads (0.65 of linear), with the gap attributable to CPU boost dropping from 4.1 to 2.5\,GHz while cycles per query stay flat (updates follow the same trend).
Across hosts with two cores each (Figure~\ref{fig:eval-scaling}b, c), \sysname{} scales updates from 4,229 to 22,661 updates/s (0.67 of linear) and search from 6,538 to 35,459 QPS (0.68 of linear), while \texttt{Shards} (0.55) widens fan-out, \texttt{FreshDiskANN} (0.57) hits lock contention, and \texttt{Replicas} exhausts DRAM past four hosts.
Normalizing against an unshared standalone host to remove socket contention, \sysname{} retains 90\% of standalone per-host update throughput at four hosts and 81\% at eight hosts, keeping coordination overhead to 10\% to 19\%.

\paragraph{Sensitivity to CXL switch latency.}
Since our CXL~2.0 device attaches directly to socket~0 without a switch (\S\ref{sec:eval-setup}), we evaluate switch-hop sensitivity by charging 200\,ns per fenced device access round against count-only mode over one fresh day at eight hosts on SIFT100M.
Adding this 200\,ns hop lowers \sysname{}'s update capacity by only 2.3\% (27.2K to 26.6K updates/s) and search capacity by 1.7\% (34.9K to 34.3K QPS at 0.958 recall), leaving P99 latency unchanged at 0.37\,ms.
\sysname{} degrades gracefully under higher CXL latency since local DRAM hints absorb most distance computations and changed-bit filtering limits CXL invalidations. These results characterize sensitivity to the injected delay model.
In contrast, lock-based \texttt{FreshDiskANN} pays the hop delay on every cross-host lock round trip and multi-list repair, losing 20\% of its update throughput (1,373 to 1,093 updates/s) and 13\% of its search throughput (3,887 to 3,380 QPS) while its P99 latency grows by 1.16$\times$.

\begin{table}[t]
\centering
\scriptsize
\renewcommand{\arraystretch}{0.92}
\setlength{\tabcolsep}{3pt}
\resizebox{\columnwidth}{!}{%
\begin{tabular}{@{}lrrrrrr@{}}
\toprule
 & \sysname{} & Shards & Replicas & FreshDiskANN & OdinANN & IP-DiskANN \\
\midrule
DRAM per host (GB) & 24.3 & 17.2 & 75.4 & 24.4 & 24.5 & 24.5 \\

Needed 64\,B lines per update & 187 & 4,410 & 905 & 886 & 826 & 4,077 \\
Records per query & 115 & 371 & 166 & 167 & 167 & 163 \\
\bottomrule
\end{tabular}}
\caption{Per-host memory and traffic (SIFT100M, $H=8$, \texttt{Replicas} $H=4$). \texttt{Shards}' records/query sum 8 shards.} %
\label{tab:costs}
\label{tab:eval-cost}
\label{tab:budget}
\label{tab:eval:dram}
\end{table}

\paragraph{Memory efficiency and CXL traffic.}
Table~\ref{tab:eval-cost} compares per-host memory and CXL traffic at eight hosts on SIFT100M.
Sharing one 62.6\,GB CXL graph, \sysname{} uses 24.3\,GB DRAM/host (matching shared-graph ports at 24.4 to 24.5\,GB while delivering 8.6$\times$ to 18.6$\times$ higher update capacity) and 257.0\,GB total cluster memory versus an estimated 603.2\,GB for eight \texttt{Replicas} (2.3$\times$ less, as \texttt{Replicas} exhausts our server's single-socket DRAM past four hosts).
Although \texttt{Shards} uses less per-host DRAM (17.2\,GB), its shard rewrites and eight-way fan-out incur 23.6$\times$ more CXL lines per update and 3.2$\times$ more records per query.
Overall, \sysname{} touches 4.4$\times$ to 23.6$\times$ fewer CXL lines per update (187 vs.\ 826 to 4,410) and reads 115 records per query (71 from CXL and the rest from its local node cache, versus 163 to 167 for shared-graph ports), explaining why it scales cleanly over one shared CXL link.

\begin{table}[t]
\centering
\scriptsize
\renewcommand{\arraystretch}{0.92}
\setlength{\tabcolsep}{4pt}
\begin{tabular}{@{}lr@{}}
\toprule
Verification Check & Result \\
\midrule
\multicolumn{2}{@{}l}{\textit{Private-cache model (1M, non-coherent, $H=2,4$, 3 seeds, 10 days)}} \\
Stale write-back corrupting exact state (Inv.~1) & 0 \\
Deleted slot resurrected / in-flight invalidation skip & 0 / 0 \\
Planted ordering defects caught (fault injection) & 6 of 6 \\
Non-coherent vs.\ coherent list-store loss / recall@10 & 0.06--0.14\% / $\pm 0.0005$ \\
\midrule
\multicolumn{2}{@{}l}{\textit{Real CXL~2.0 expander and DRAM (100M, all timed windows)}} \\
Invalid answers, final-$k$ validation on (Inv.~2, $H=1$--$8$) & 0 of 1.52B \\
Invalid answers, validation off (control, $H=8$) & 5 of 20.7M \\
Exact-state index rows differing from fresh build & 0 \\
Benign hint-list word diffs (2 of 5 ablation arms) & 0 invalid answers \\
\bottomrule
\end{tabular}
\caption{Correctness checks across our non-coherent private-cache model and 100M device runs.}
\label{tab:correct}
\label{tab:eval-correctness}
\end{table}

\paragraph{Correctness without cache coherence.}
\label{sec:eval-correct}\label{sec:eval:fidelity}\label{sec:eval-fidelity}\label{sec:eval-fid}
Table~\ref{tab:eval-correctness} verifies our invariants (\S\ref{sec:correctness}) across two testbeds and a negative control.
First, in our private-cache model (where uninvalidated reads return stale lines and unflushed writes stay private), the full \sysname{} binary passes all exact-state and concurrency checks with zero violations while catching all six planted ordering defects.
Comparing non-coherent against coherent caches on the same traces at matched beam width shows only 0.06\% to 0.14\% lost neighbor-list stores (whole-line overwrites drop from $2\text{--}3\times 10^5$ without our ordering safeguards to 3--6 with them), keeping recall@10 and self-hit within $\pm 0.0005$.
Second, a post-window census across all 100M device and DRAM runs finds zero invalid answers in 1.52 billion results and zero exact-state index-row discrepancies.
Third, disabling final-$k$ validation immediately leaks five deleted vectors in 20.7M answers at eight hosts, confirming that end-validation is essential, whereas benign one-word hint-list differences observed in two reduced ablation arms still yield zero invalid answers under Invariant~2 (\S\ref{sec:correctness}).

\vspace{-10pt}

\section{Discussion and Limitations}
\label{sec:discussion}
\label{sec:eval:sens}
\label{sec:eval-limits}
\vspace{-5pt}
\paragraph{What only a real pool can show.}
Our single-server expander testbed and 1M-point private-cache model (\S\ref{sec:eval-correct}) cannot measure physical CXL switch contention or independent host caches.
On our direct-attached device, CXL latency accounts for 3.2--3.5\% of query cycles, and real switched multi-host performance remains unverified.

\paragraph{Failures, membership, and aging.}
Crashed hosts never yield invalid answers since partial list edits are hints and unpublished inserts or deletes commit only at a single \texttt{meta} write.
Reclaiming a crashed host's slots via heartbeat leases~\cite{gray1989leases} and a \texttt{meta} free-list scan remains future work, and static ownership ($\mathit{hash}(\mathit{tag}) \bmod H$) requires offline repartitioning for membership changes.
Since recall drifts under churn in every system (\S\ref{sec:eval-days}), \sysname{} periodically rebuilds aged indexes. Our 20-day churn experiments evaluate operation between rebuilds, excluding periodic rebuild cost.

\paragraph{CXL~3.x coherence.}
CXL~3.x hardware coherence could replace explicit invalidations, though early platforms keep only small regions coherent~\cite{tigon,megalon}.
Line-level currency also does not guarantee graph consistency, so exact-edit designs still pay lock round trips, whereas \sysname{} coordinates visibility and still needs logs for host-DRAM hints.
All three mechanisms are dataset-agnostic, depending only on vector size for final-$k$ validation and PQ size for \texttt{meta} and hints.

\vspace{-10pt}
\section{Related Work}
\label{sec:related}
\vspace{-5pt}
\paragraph{Vector search beyond one machine's DRAM.}
Out-of-core indexes store graphs~\cite{diskann,wang2024starling,pipeann,dgai} or posting lists~\cite{chen2021spann,helmsman} on SSDs, CXL-ANNS serves a static CXL graph with near-data caching~\cite{jang2023cxlanns}, RDMA systems traverse disaggregated memory pools~\cite{riftann,cotra,shine,fang2026dhnsw,yin2026distvs,horizann}, GPU engines accelerate traversal~\cite{sweepann,flowann,svfusion,grand}, and vector databases shard or replicate whole indexes~\cite{milvus,manu,vearch,adbv,pyramid,harmony,sun2025gaussdb,zhang2023vbase}.
Unlike these static, single-writer, or replicated designs, \sysname{} lets every host concurrently update one shared copy.

\paragraph{Dynamic graph indexes.}
Prior engines handle inserts via buffered merges~\cite{freshdiskann}, direct on-disk updates~\cite{odinann}, or single-writer phases~\cite{manohar2024parlayann}, and repair deletes in place~\cite{ipdiskann,wolverine,conda,merit,greator} or lazily~\cite{cleanann,hnswlib}.
Partitioned~\cite{spfresh,quake,prairiefire} and GPU indexes~\cite{svfusion,grand} also update in place.
All keep the index exact on one coherent host, whereas \sysname{} keeps only returned answers exact, using substitute-neighbor lines as forwarding tombstones~\cite{lomet1975scheme,baker1978list} and rolling sweeps for repair.

\paragraph{Shared memory without coherence.}
CXL characterizations~\cite{cxl-demystify,directcxl} ground our cost model.
Prior CXL systems pool single-owner pages~\cite{pond,maruf2023tpp,zhong2024tiers}, rely on coherent regions~\cite{tigon,megalon}, add crash-safe reference counting~\cite{cxl-shm}, share memory across frameworks~\cite{men2026duhu}, or build shared logs~\cite{chen2026borges}, while log-replayed replicas~\cite{calciu2017nr,bhardwaj2021nros,kumar2019graphone} and software DSM~\cite{li1989ivy,keleher1994treadmarks} propagate writes across nodes.
\sysname{} refreshes partial hint replicas from single-writer rings~\cite{dragojevic2014farm} without coherent regions or cross-host atomics, using selective processing akin to scalable commutativity~\cite{clements2013commutativity} and delegation~\cite{hendler2010flat,roghanchi2017ffwd}.

\paragraph{Stale routes and optimistic validation.}
B-link right-links~\cite{lehman1981blink}, Bw-tree delta chains~\cite{levandoski2013bwtree}, lazy replicas~\cite{johnson1993lazy}, and disaggregated-memory caches~\cite{wang2022sherman,luo2023smart,tsai2020clover} handle stale pointers via routing or retry, whereas \sysname{} routes through substitute lines without retrying.
Final-$k$ validation adapts optimistic versioned reads~\cite{mitchell2013rdma,dragojevic2014farm,boehm2012seqlocks}, read-gated reuse adapts epoch reclamation~\cite{hart2007performance,desnoyers2012implementations}, and racy hint edits follow Hogwild!'s collision tolerance~\cite{niu2011hogwild}.

\vspace{-10pt}
\section{Conclusion}
\label{sec:conclusion}
\vspace{-10pt}
Through state separation, visibility coordination, and selective change processing, Clearline delivers verified exact results and near-DRAM dynamic ANNS across emulated hosts on a CXL~2.0 expander without coherence or atomics. Switch-attached hosts and dynamic membership remain future work.

{\footnotesize \bibliographystyle{acm}
\bibliography{refs}}

\end{document}